# Nanoscale quality-factor collapse and avoided-crossing phonon conversion at a van der Waals step

**Yichao Zhang[1,†], Swarit Ahmed Shadman[1], David J. Flannigan[1]***

[1]Department of Chemical Engineering and Materials Science, University of Minnesota, 421 Washington Avenue SE, Minneapolis, MN 55455, USA.

*Corresponding author. Email: flan0076@umn.edu

[†]Present address: Department of Materials Science and Engineering, University of Maryland, College Park, MD 20742, USA.

## Abstract

Atomic and multilayer surface steps interrupt every two-dimensional van der Waals crystal, yet whether an individual step drains nanomechanical cavity coherence or converts gigahertz vibrational modes remains unknown. Using polarization-selective, multi-tilt four-dimensional ultrafast electron microscopy across a 16-layer (9.8-nanometer) step in freestanding hexagonal molybdenum disulfide ($2H\text{-}MoS_2$), we uncover a nanoscale radiative damping and mode-conversion mechanism. First, local thickness-breathing cavity quality factors plunge by nearly 80% approaching the step despite freestanding suspension in vacuum. Second, tilting onto the [0001] zone axis extinguishes vertical breathing contrast and directly images directional 6.7-kilometer-per-second in-plane Lamb wavepackets frequency-locked across both terraces; elastodynamic modeling shows that unbalanced cross-plane Poisson stress at the step converts trapped vertical modes across an avoided crossing into guided waves, closely reproducing the quality-factor collapse. Third, step-edge frequency softening extends fivefold to sixfold beyond welded Saint-Venant limits, revealing an order-of-magnitude softer boundary-layer interlayer shear compliance.

## INTRODUCTION

Coherent gigahertz-to-terahertz (GHz–THz) acoustic phonons govern picosecond strain transport, interfacial heat flow, optomechanical transduction, and quantum-acoustic coupling in two-dimensional (2D) van der Waals (vdW) crystals (*1–9*). Unlike conventional three-dimensional solids, layered crystals such as hexagonal molybdenum disulfide ($2H\text{-}MoS_2$) combine stiff, covalently bonded basal sheets with compliant out-of-plane compression and weak interlayer shear forces (*10–15*). When an ultrafast laser pulse excites a freestanding layered flake of thickness $h$, rapid thermoelastic and electronic stress launches a standing out-of-plane thickness-breathing oscillation at $f_B = v_c/(2h)$, where $v_c$ is the cross-plane longitudinal sound speed. Each atomically flat terrace therefore forms an intrinsic nanomechanical cavity whose eigenfrequency and ring-down quality factor ($Q$) encode local interlayer coupling and acoustic dissipation pathways (*16–19*).

Real exfoliated, grown, and stacked 2D crystals are invariably interrupted by atomic and multilayer surface steps (*20–26*). In standard one-dimensional (1D) resonator models, a freestanding layered membrane suspended in high vacuum under wide-field excitation lacks substrate clamping loss, predicting uniformly high cavity $Q$ across each terrace (*16, 19*). A surface step of height $\Delta h$, however, breaks continuous in-plane translational symmetry where two terraces of mismatched vertical breathing frequencies ($h_1$ and $h_2 = h_1 + \Delta h$) meet across continuous basal planes. Broken symmetry at such a step can in principle unlock radiative acoustic loss by scattering trapped vertical cavity modes across an avoided (symmetry-forbidden) dispersion crossing into laterally propagating guided plate waves (*24*). Simultaneously, whereas Saint-Venant's principle in rigidly welded solids restricts step-edge stress perturbations to a narrow zone comparable to the plate thickness (*27–30, 34, 35*), weak vdW interfaces can stretch boundary-layer disturbances far into adjacent terraces if an unconfined step riser unlocks tangential interlayer slip and out-of-plane relaxation (*31–33, 36–39*). Determining whether an individual step drains freestanding resonator coherence $Q$, how it couples vertical cavities to guided waves, and how deeply slip compliance penetrates into adjacent terraces is central to overcoming defect-limited lifetimes in 2D nanoresonators.

Answering these questions requires combining nanometer spatial resolution, picosecond time resolution, and independent selectivity to out-of-plane versus in-plane lattice displacements across the same defect. Ultrafast optical pump–probe spectroscopies have shown that suspending $MoS_2$ flakes eliminates vertical substrate leakage and boosts baseline cavity $Q$ by an order of magnitude ($Q \approx 55$ to 150), yet suspended multilayer cavities still experience unexplained coherence losses that micrometer-scale focal spots can only model phenomenologically (*7, 16–19*)—unable to distinguish localized radiative Lamb-wave conversion at free risers and edges from frictional interlayer slip or inhomogeneous spatial-averaging dephasing. Femtosecond electron and x-ray diffraction likewise average over micrometer areas (*40, 41, 48*), whereas vibrational electron energy-loss spectroscopy probes equilibrium terahertz edge states above the gigahertz cavity regime (*50*). Four-dimensional ultrafast electron microscopy (4D-UEM) images coherent lattice motion directly in space and time (*42–47, 49*). Previous 4D-UEM studies identified delayed basal strain waves near a kinked $MoS_2$ terrace (*22, 44*), localized step-edge frequency shifts from time-integrated spectra (*20*), spin-mediated shear cavities (*25*), and static curvature-modulated amplitude competition among vertical standing modes in a uniform-thickness vdW ferroelectric where surface steps remained passive and laterally propagating waves were absent (*51*). However, single-tilt time-integrated measurements could not determine whether a surface step collapses freestanding cavity $Q$ in vacuum, could not isolate cross-terrace guided-wave conversion or its underlying dispersion crossing, and yielded an apparent inverse thickness trend (*20*) that obscured anisotropic Saint-Venant shear-slip mechanics.

Here, we resolve these questions by using crystallographic tilt in 4D-UEM as a polarization-selective filter across an individual 16-layer ($\Delta h = 9.8$ nm) surface step separating 43-layer (26.4 nm) and 59-layer (36.3 nm) terraces in freestanding 2H-$MoS_2$. Combining multi-tilt and multi-magnification 4D-UEM imaging with anisotropic plate theory and lossless 2D elastodynamic simulations reveals three linked discoveries. First, spatially resolved time-domain ring-down mapping uncovers a 77 and 80% collapse in freestanding cavity $Q$ approaching the step on the 43- and 59-layer terraces, respectively, in vacuum. Second, tilting onto the [0001] zone axis extinguishes vertical breathing contrast and directly images directional 6.7-km/s in-plane Lamb wavepackets frequency-locked across both terraces to the 43.3-GHz cavity of the thicker terrace, demonstrating resonant phonon conversion across a Poisson-mediated avoided crossing. Third, 3D step-normal and multi-tilt profiling reveals symmetric 76- to 90-nm frequency-softening halos—fivefold to sixfold wider than welded bulk Saint-Venant limits—quantifying an order-of-magnitude softer boundary-layer shear compliance while lossless 2D simulations show that broken-symmetry Lamb-wave radiation drives the vacuum $Q$ collapse.

# RESULTS

## Multi-tilt separation of acoustic cavities and basal waves

Separating trapped vertical cavity resonances from laterally propagating waves at a single nanoscale defect requires independently reading out out-of-plane and in-plane lattice motion across the same boundary. In bright-field 4D-UEM, dark bend contours trace loci where slight static curvature brings a crystal family into the Bragg diffraction condition. Picosecond acoustic strain rocks the local lattice planes and shifts these contours laterally, producing intensity modulations $\Delta I(x, y, t)$ proportional to $\mathbf{g} \cdot \mathbf{u}$, where $\mathbf{g}$ is the active reciprocal-lattice vector and $\mathbf{u}$ is the local displacement field (*46, 47*). Crystallographic tilt therefore acts much like an optical polarizer for nanoscale lattice vibrations (Fig. 1A). Tilting a freestanding 2H-$MoS_2$ flake away from its $c$-axis surface normal introduces a substantial out-of-plane scattering component ($\mathbf{g} \cdot \mathbf{u}_z \neq 0$), turning bend contours into sensitive transducers of quantized vertical thickness-breathing oscillations (*20, 22*). Conversely, aligning the 200-keV electron beam along the [0001] zone axis restricts diffraction to in-plane $\{hk0\}$ reflections, kinematically extinguishing vertical breathing contrast ($\mathbf{g} \cdot \mathbf{u}_z \approx 0$) while preserving full sensitivity ($\mathbf{g} \cdot \mathbf{u}_{\parallel} \neq 0$) to horizontal basal-plane acoustic waves.

We implemented this orientation-selective imaging strategy across a discrete surface step (denoted Step A) in a freestanding 2H-$MoS_2$ crystal suspended across an open copper-grid window (Fig. 1, B to F; Materials and Methods; and section S1, fig. S1, and table S1). In the primary 29°-tilted bright-field image and pixel-wise Fourier frequency map (Fig. 1, B and C, and movie S1), Step A appears as a straight crystallographic boundary ($d_\perp = 0$, green dashed line) cleanly dividing the crystal into two spatially uniform vertical acoustic cavities. Using bulk 2H-$MoS_2$ *c*-axis elasticity ($v_{\mathrm{c}} = 3.21$ km/s) (*10*) and thickness characterization of this stepped region (*20*), the two resonator domains correspond to a 43-monolayer terrace ($h_1 = 26.4$ nm; 43L) and a 59-monolayer terrace ($h_2 = 36.3$ nm; 59L) separated by an unconfined 16-layer ($\Delta h = 9.8$ nm) step riser. Deep inside each terrace within contour-aligned analysis corridors (Fig. 1B), vertical breathing frequencies plateau at $f_{1,\infty} = 59.98 \pm 0.06$ GHz on 43L and $f_{2,\infty} = 43.25 \pm 0.03$ GHz on 59L (Table 1), matching bulk standing-wave cutoffs within ~1 to 2% (Materials and Methods; a structurally distinct lower-left moiré sector near 34.7 GHz does not intersect either corridor, fig. S5B). Replicating 4D-UEM imaging across the identical step at increased spatial magnification (3.81 nm/pixel) at 29° tilt (Fig. 1D), at an intermediate 19° tilt (Fig. 1E), and directly down the 0° [0001] zone axis (Fig. 1F) establishes a self-contained platform for linking local cavity dissipation directly to guided-wave conversion and boundary-layer mechanics.

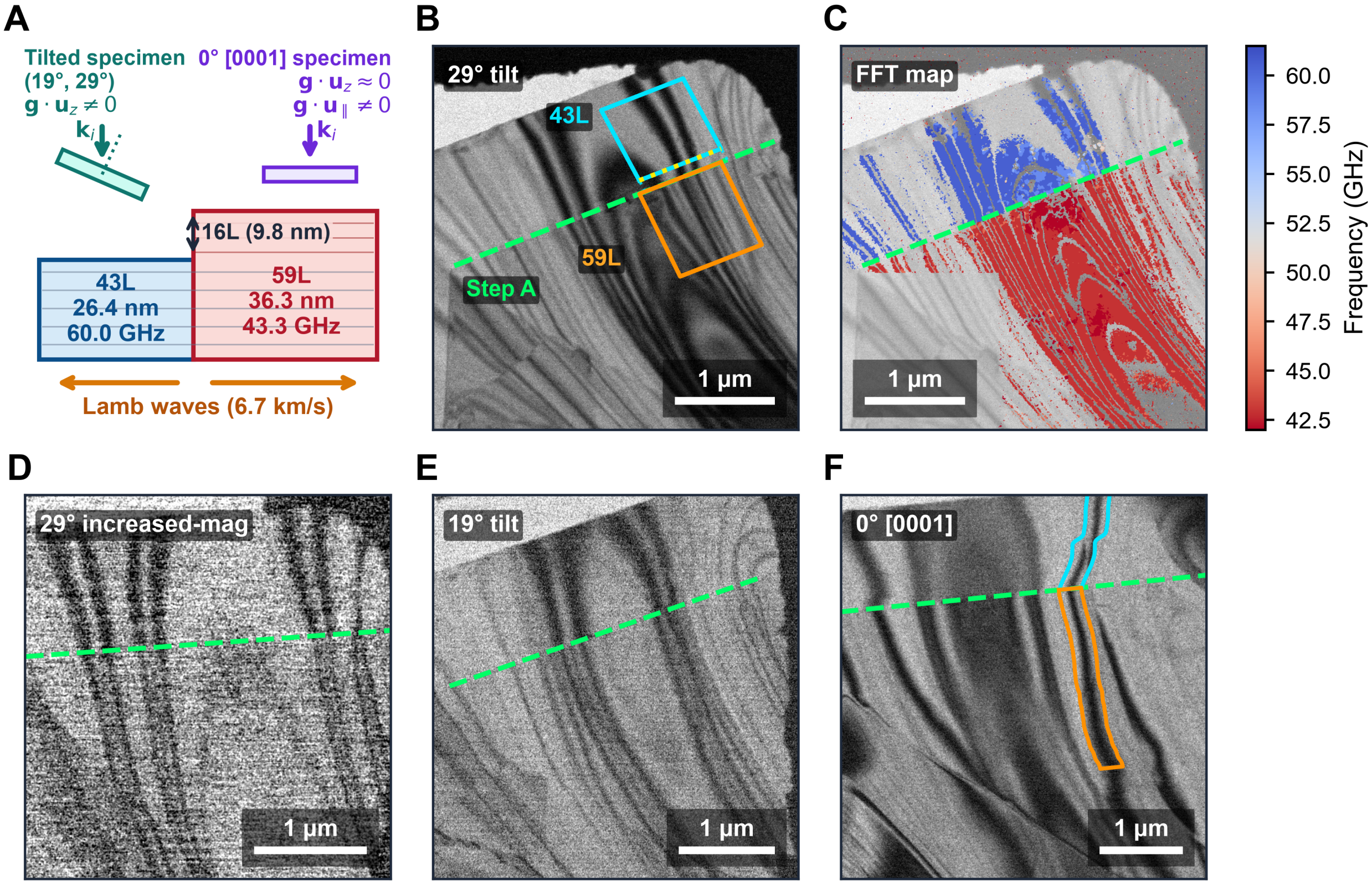

**Fig. 1. Polarization-selective multi-tilt 4D-UEM across an individual surface step in freestanding 2H-$MoS_2$.** (**A**) Schematic of orientation-selective 4D-UEM probing across Step A ($\Delta h$ = 9.8 nm, 16 monolayers) separating the 43L ($h_1$ = 26.4 nm) and 59L ($h_2$ = 36.3 nm) terraces. Tilting the specimen (19°, 29°) relative to the fixed incident electron beam wavevector $\mathbf{k}_\mathrm{i}$ senses out-of-plane cavity breathing ($\mathbf{g} \cdot \mathbf{u}_\mathrm{z} \neq 0$), whereas 0° [0001] zone-axis specimen alignment suppresses vertical motion ($\mathbf{g} \cdot \mathbf{u}_\mathrm{z} \approx 0$) to isolate in-plane basal waves ($\mathbf{g} \cdot \mathbf{u}_\parallel \neq 0$). (**B**) Pre-pump bright-field (BF) image at 29° tilt (5.51 nm/pixel) marking the Step A riser (green dashed line, $d_\perp = 0$) and contour-aligned corridors on 43L (cyan, ROI 1, with yellow dotted 125-nm fit onset) and 59L (orange, ROI 2). (**C**) Pixel-wise dominant cavity frequency map at 29° tilt resolving the 60.0-GHz (43L) and 43.3-GHz (59L) resonator domains (gray regions denote pixels below the contour SNR threshold and the masked lower-left 34.7-GHz moiré sector; fig. S5B). (**D to F**) Complementary pre-pump BF images across the same step at 29° increased magnification (3.81 nm/pixel) (**D**), 19° tilt (8.51 nm/pixel) (**E**), and the 0° [0001] zone axis (8.51 nm/pixel, marking tracked 43L cyan and 59L orange contour corridors) (**F**). Scale bars, 1 μm (**B to F**).

## Step-induced collapse of freestanding cavity quality factors

Whether a nanoscale surface step acts merely as a passive boundary between two independent resonators or actively drains coherent mechanical energy from a freestanding 2D cavity is a central open question in layered nanomechanics. At first sight, a crystal suspended in high vacuum under wide-field (120-μm) optical excitation lacks the two extrinsic loss channels that ordinarily damp thin-film acoustic resonators: there is no underlying substrate into which longitudinal waves can leak, and the optical spot is three orders of magnitude wider than the nanometer plate thickness, preventing lateral focal-spot walk-off. Standard 1D Fabry–Pérot models therefore predict uniformly high quality factors right up to the step (*16, 19*). Four-dimensional UEM measurements on stepped $MoS_2$ analyzed time-integrated Fourier power spectra to track peak frequencies without resolving spatial variations in ring-down lifetime (*20*). Because opposite flanks of a curved Bragg contour oscillate 180° out of phase as the lattice rocks (*46, 47*), we demodulated each contour strip via leading-mode singular value decomposition (SVD) and fitted broadband (>18 GHz) post-excitation waveforms directly to damped cosines—avoiding artificial spectral-filter broadening—to map the local decay rate $\Gamma_j(d_\perp) = 1/\tau_j(d_\perp)$ and quality factor $Q_j = \pi f_j/\Gamma_j$ as a function of perpendicular distance $d_\perp$ from Step A at ~11-nm spatial intervals (Materials and Methods and section S3, figs. S3 and S4).

Time-domain breathing waveforms on the 59L terrace immediately reveal a dramatic collapse of vibrational coherence near the step riser (Fig. 2A and movie S1). Deep inside the terrace interior ($d_\perp = 579$ nm), vertical thickness-breathing oscillations ring persistently throughout the 215-ps observation window ($Q = 127$). Right beside Step A ($d_\perp = 39$ nm), by contrast, the oscillation damps out within ~100 ps ($Q = 16.8$). Continuous spatial profiles across both terraces confirm this pronounced near-step dissipation (Fig. 2, B and C, and Table 1): far from the step, interior cavity quality factors reach $Q_{1,\infty} = 146.6$ (lifetime $\tau_{1,\infty} = 778$ ps) on 43L and $Q_{2,\infty} = 69.5$ ($\tau_{2,\infty} = 511$ ps) on 59L—matching all-optical benchmarks on suspended $MoS_2$ nanocavities at 44 to 61 GHz ($Q \approx 55$ to 150) (*16, 19*). Approaching the step, however, local quality factors plunge by 77% to $Q_{1,\text{step}} = 34.0$ on 43L and by 80% to $Q_{2,\text{step}} = 14.0$ on 59L, accompanied by a fourfold to fivefold surge in ring-down decay rate $\Gamma$ (Fig. 2C), with propagated uncertainties confirming tightly constrained near-step $Q$ values while interior uncertainties widen naturally as lifetimes exceed the 201-ps fit window. (On the 2.5-fold more flexurally compliant 43L terrace at 29° tilt, contour pinching from static step-transition bending and 43.3-GHz near-field driving creates a nonmonotonic zone within $d_\perp < 125$ nm that is excluded from baseline fits [Fig. 1B and fig. S1C]; retaining all 43L strips down to $d_\perp = 0$ yields an even steeper 90% $Q$ drop, section S1.) Spatially binned profiles across independent 29°-tilted, 19°-tilted, and increased-magnification (3.81 nm/pixel) 29°-tilted scan series—as well as randomized delay-order controls—reproduce this steep near-step $Q$ collapse across both terraces and every imaging geometry (Fig. 2D and table S1). Because each SVD-demodulated strip spans only ~11 nm under uniform wide-field (120-μm) illumination—while the adjacent terrace interior on the same suspended crystal maintains $Q = 70$ to 147 under identical photoexcitation—this near-step $Q$ collapse rules out support-line thermal slack, spatially uniform carrier or anharmonic damping, and coarse ensemble-averaging dephasing. Even in vacuum, a single 16-layer step acts as a potent localized acoustic energy sink, posing an immediate physical question: where does the missing cavity energy go?

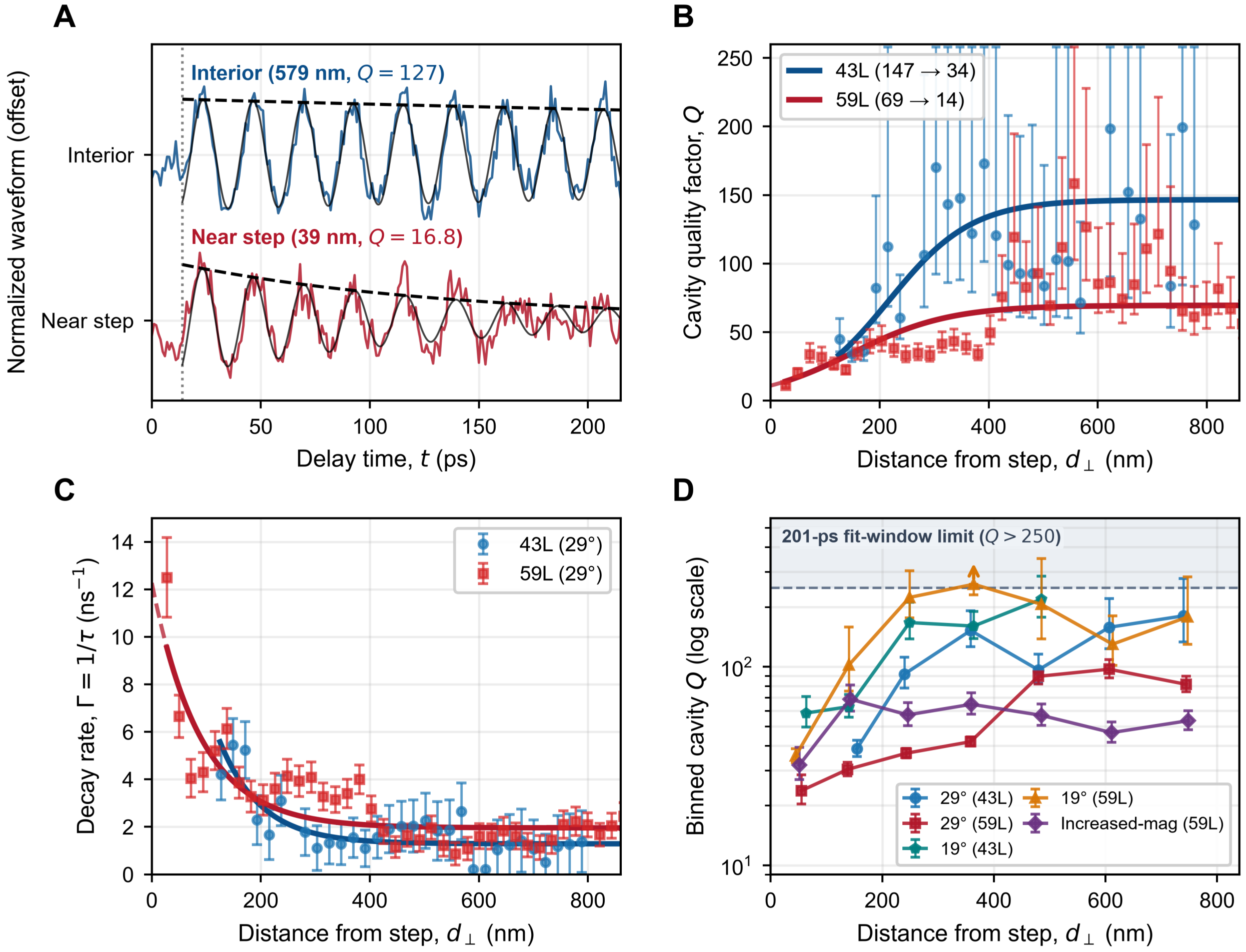

**Fig. 2. Step-induced collapse of freestanding cavity quality factors in vacuum.** (**A**) Representative broadband (>18 GHz) time-domain breathing waveforms on 59L contrasting persistent oscillation in the terrace interior ($d_\perp = 579$ nm, $Q = 127$, navy) against rapid damping near Step A ($d_\perp = 39$ nm, $Q = 16.8$, crimson), overlaid with damped-cosine fits (thin black curves) and exponential envelopes (dashed black lines; vertical dotted line marks the $t = 14$ ps fit onset). (**B**) Spatial profiles of local cavity quality factor $Q_j(d_\perp) = \pi f_j/\Gamma_j$ showing a 77% drop on 43L (147 → 34; blue circles and navy curve; eight nearly undamped interior strips with $Q > 260$ lie above the vertical axis range) and an 80% drop on 59L (69 → 14; red squares and crimson curve), plotted every second strip with asymmetric ±1 s.e. intervals propagated from $\Gamma_j \pm \sigma_{\Gamma,j}$. (**C**) Corresponding ring-down decay rates $\Gamma_j(d_\perp) = 1/\tau_j$ (plotted every second strip; error bars denote ±1 nonlinear-fit s.e.). (**D**) Inverse-variance-weighted spatially binned $Q(d_\perp)$ profiles (with asymmetric ±1 s.e. bars; semi-logarithmic scale) demonstrating reproducible near-step $Q$ collapse across 29°-tilt (43L and 59L), 19°-tilt (43L for $d_\perp \leq 545$ nm and 59L), and 3.81-nm/pixel increased-magnification 29°-tilt (59L) scans; shaded band ($Q > 250$) indicates the 201-ps fit-window resolution ceiling (upward arrow denotes a lower-bound interior bin).

## Step-launched Lamb waves across an avoided crossing

To test directly whether Step A drains vertical breathing cavities by converting trapped out-of-plane vibrations into laterally propagating guided waves, we tilted the crystal onto its [0001] zone axis (Fig. 1F). In this orientation, vertical *c*-axis breathing motion produces negligible diffraction contrast ($\mathbf{g} \cdot \mathbf{u}_z \approx 0$), selectively isolating in-plane basal displacements $\mathbf{u}_{\parallel}$. Whereas fixed-orientation imaging near a 52-nm kinked $MoS_2$ terrace detected 36.7-GHz basal strain waves emerging after *c*-axis excitation (*22*) and uniform-thickness ferroelectric imaging showed purely standing modes with passive step lines (*51*), whether an individual surface step directly converts quantized terrace breathing cavities into frequency-locked guided waves—and what dispersion mechanism mediates that coupling—had remained unknown.

Contour-tracked space–time plots constructed along a continuous [0001] Bragg bend contour crossing Step A—projected onto exact perpendicular step distance $d_{\perp}$—capture ~8 coherent, sloped individual wavefronts streaming directly out of the step riser immediately after photoexcitation (Fig. 3, A and B, and movie S2). Across the wide 59L terrace, outgoing ($+d_{\perp}$) wavepackets expand behind a causal leading envelope bounded by the long-wavelength $S_0$ sheet-wave speed ($v_{S0} = 6.71$ km/s, black dashed line in Fig. 3B), while individual phase crests inside the dispersive packet advance at a slightly steeper phase speed of $v_p = 7.80$ km/s (7.6 to 7.8 km/s, Table 1; matching the $7.8 \pm 0.3$ km/s basal phase speed observed in Ref. (*22*)). Across the narrower ~1.15-μm 43L terrace bounded by Step A and the unbound outer vacuum edge, sloped outgoing wavefronts likewise launch directly from Step A alongside weaker counter-propagating fronts from the free outer edge (Fig. 3A)—confirming that any traction-free lateral termination converts vertical Poisson stress into guided in-plane waves. Directional 2D Fourier dispersion maps provide the smoking gun of cavity-to-waveguide mode conversion: outgoing [0001] basal wave power on *both* terraces—even on the thinner 43L terrace whose own vertical breathing cavity oscillates at 60.0 GHz—peaks sharply at 42 to 44 GHz (43.0 GHz on 59L, 43.9 GHz on 43L; outgoing-to-incoming power ratios of 5.8× and 3.4×; Fig. 3, C and D). The 43.3-GHz vertical breathing cavity of the thicker 59L terrace thus resonantly drives frequency-locked horizontal waves across both sides of the step.

Anisotropic Rayleigh–Lamb plate theory (*10, 52, 53*) explains both the resonant conversion pathway and the observed envelope-versus-phase velocity dispersion (Fig. 3, C and D, and section S5). At long wavelengths, the fundamental symmetric plate mode $S_0$ is a compressional in-plane sheet wave propagating at the thickness-independent speed $v_{S0} = [(C_{11} - C_{13}^2/C_{33})/\rho]^{1/2} = 6.71$ km/s—matching low-frequency guided waves measured optically over micrometer distances (*17*) and bounding the leading causal wavepacket front in Fig. 3B. Meanwhile, the first higher-order symmetric branch $S_1$ originates at zero in-plane wavevector ($k_{\perp} = 0$) as the purely vertical thickness-breathing cavity resonance $f_B$. Where the rising $S_0$ dispersion line approaches the horizontal $S_1$ cavity cutoff—at the phase-matching wavevector

$$k^*_{\perp,j} \approx 2\pi f_{j,\infty} / v_{S0}, \qquad v_{S0} = [(C_{11} - C_{13}^2 / C_{33}) / \rho]^{1/2} \qquad (1)$$

corresponding to $k^*_{\perp,2} = 0.0405$ rad/nm (155-nm uncoupled wavelength) on 59L—both branches share identical *z*-even mirror symmetry, forbidding their intersection. Off-diagonal cross-plane Poisson stiffness ($C_{13} = 23$ GPa) couples vertical breathing to horizontal compression and opens a 7.9-GHz $S_0$–$S_1$ avoided (symmetry-forbidden) crossing (Fig. 3D and fig. S6, A and B; setting $C_{13} = 0$ collapses the gap by >99%, section S5). Near this crossing, the hybridized eigenstates share nearly equal out-of-plane and in-plane polarization, and level repulsion bends the dispersion branches apart so that 43-GHz hybridized phase crests near $k_\perp \approx 0.035$ rad/nm ($\lambda \approx 182$ nm) travel at phase velocity $v_p = 2\pi f/k_\perp \approx 7.8$ km/s inside the 6.71-km/s causal group envelope—reconciling micrometer optical sheet speeds (*17*) with ~40-GHz 4D-UEM phase speeds (*22*).

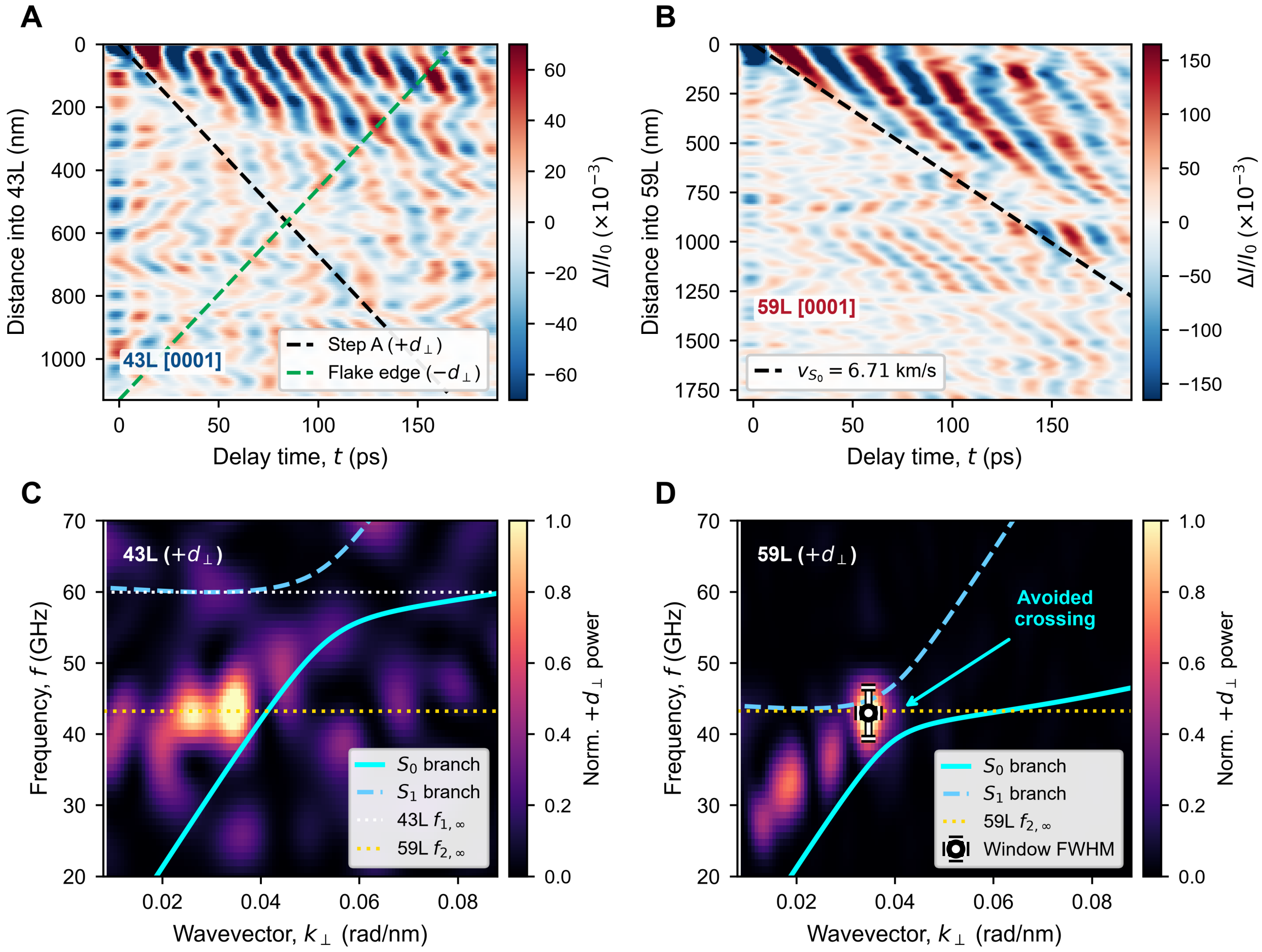

**Fig. 3. Direct [0001] zone-axis imaging of step-launched Lamb waves and $S_0$–$S_1$ avoided-crossing hybridization.** (**A** and **B**) Band-passed (25 to 52 GHz) contour-tracked [0001] zone-axis space–time wavefields versus perpendicular

distance $d_\perp$ from Step A across 43L (**A**) and 59L (**B**). Black dashed lines mark the causal long-wavelength $S_0$ packet-front speed $v_{S0}$ = 6.71 km/s (dispersive 2D-FFT phase-crest speed $v_p$ = 7.80 km/s at 43.0 GHz on 59L); green dashed line in (**A**) marks counter-propagating fronts from the outer 43L flake edge. (**C and D**) Normalized forward ($+d_\perp$) 2D Fourier dispersion spectra on 43L (**C**) and 59L (**D**) overlaid with exact orthotropic Rayleigh–Lamb $S_0$ (solid cyan) and $S_1$ (dashed sky-blue) branches and interior breathing cavity frequencies $f_{1,\infty}$ (white dotted) and $f_{2,\infty}$ (gold dotted). White crossbars in (**D**) denote the finite-window Fourier resolution full width at half maximum at the $S_0$–$S_1$ avoided crossing.

## Fivefold Saint-Venant stretching and interlayer slip compliance

Beyond radiating guided waves, the spatial reach of step-edge frequency softening directly probes the mechanical rigidity and interlayer shear coupling of the boundary itself. If molecular layers across the 43L/59L junction remained rigidly welded together, elastic boundary disturbances would heal within less than 20 nm of the riser. While single-tilt imaging detected nanometer frequency red-shifts across this step (*20*), single-contour arc coordinates suggested an inverted thickness dependence (a wider shift zone on 43L than on 59L) without testing anisotropic Saint-Venant shear-lag mechanics. Projecting 3D contour corridors strictly onto perpendicular distance $d_\perp$ from the crystallographic Step A riser reveals smooth, symmetric red-shifts of the vertical breathing frequency approaching the step from both terraces (Fig. 4, A and B). Fitting the spatial frequency centroids—excluding the $d_\perp < 125$ nm static-bending and cross-terrace near-field dip on the thinner 43L terrace (where uncropped fitting to $d_\perp = 0$ yields an even wider apparent softening zone; section S1 and fig. S1C)—to an exponential boundary-layer recovery,

$$f_j(d_\perp) = f_{j,\infty} - A_j \exp(-d_\perp / \delta_j) \qquad (2)$$

yields characteristic decay lengths of $\delta_1 = 76.2 \pm 41.7$ nm on 43L and $\delta_2 = 89.9 \pm 42.7$ nm on 59L (Fig. 4C and Table 1)—resolving the single-contour apparent thickness asymmetry into symmetric boundary halos spanning ~2.5 to 2.9 plate thicknesses on both sides of the junction. These conservative moving-block bootstrap standard errors (versus ±19 nm from unweighted least squares) reflect sub-gigahertz frequency shifts resolved across a 222-ps window together with spatial autocorrelation across adjacent contour strips; nevertheless, the right-skewed 95% confidence lower bounds (36.2 nm on 43L and 45.4 nm on 59L; Table 1) remain more than double the welded bulk limits, confining $C_{44}^{\mathrm{eff}}$ across both terraces to 0.12 to 3.63 GPa—well below the 19.0-GPa bulk modulus (Fig. 4D). Independent 19°-tilted imaging reproduces this ~100-nm decay scale on 59L ($\delta_2 = 131.9 \pm 69.2$ nm; Fig. 4, C and D), randomized delay-order scans exclude slow instrumental drift (section S4 and fig. S5A), and 50-trial synthetic dynamical diffraction benchmarks confirm that nonlinear Bragg rocking-curve contrast shifts recovered decay lengths by <1 nm and cannot broaden a welded step into an apparent ~80- to 90-nm halo (Materials and Methods and section S3, fig. S3, and tables S2 and S3).

Orthotropic Saint-Venant elasticity quantifies the interfacial compliance encoded by these extended halos. Across a layered strip of thickness $h_{\mathrm{j}}$, stiff covalent basal sheets ($C_{11} = 238$ GPa) resist in-plane stretching while interlayer shear ($C_{44}$) transfers stress vertically between sheets, stretching the elastic healing length in proportion to $(C_{11}/C_{44}^{\mathrm{eff}})^{1/2}$ (*34–36*). Even with bulk 2H-$MoS_2$ anisotropy ($C_{44} = 19.0$ GPa) (*10*), an ideally welded crystal heals step-edge perturbations within $\delta_{1,\mathrm{pin}} = 13.1$ nm on 43L and $\delta_{2,\mathrm{pin}} = 18.0$ nm on 59L (dotted and dashed curves in Fig. 4C). Our measured 76- to 90-nm halos exceed welded bulk limits by fivefold to sixfold ($p \leq 0.002$; section S2). This fivefold to sixfold boundary-layer stretching parallels how interlayer slip across weak vdW planes lowers the bending stiffness of multilayer graphene far below welded-plate predictions (*32, 36*). Inverting the exact orthotropic strip relation yields an order-of-magnitude softer effective boundary-layer shear modulus of $C_{44}^{\mathrm{eff}} = 0.69$ GPa on 43L and 0.94 GPa on 59L (Fig. 4D and Table 1), paired with near-step out-of-plane dilation ($\Delta C_{33} < 0$) at the unconfined 16-layer riser that produces bilateral red-shifts on both terraces (*20*) (section S2 and fig. S2).

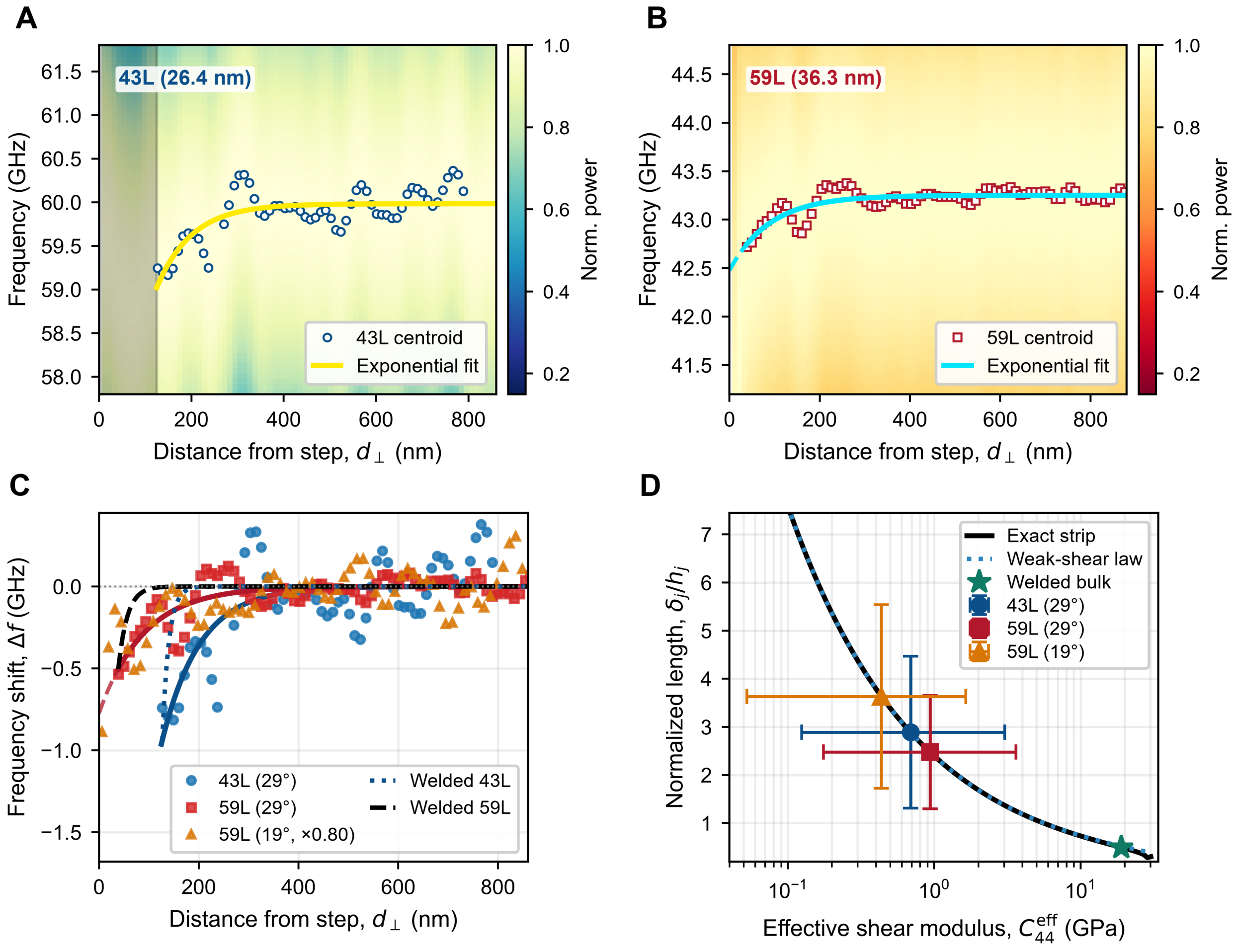

**Fig. 4. Fivefold Saint-Venant boundary-layer stretching and interlayer shear-slip compliance.** (**A** and **B**) Row-normalized variance-weighted spectral stacks and extracted breathing-mode centroids $f_j(d_\perp)$ versus perpendicular distance $d_\perp$ from Step A on 43L ($\delta_1 = 76.2 \pm 41.7$ nm; gray band marks the excluded <125-nm near-step dip) (**A**) and 59L ($\delta_2 = 89.9 \pm 42.7$ nm; dashed segment below 39 nm indicates extrapolation to $d_\perp = 0$) (**B**). (**C**) Spatial frequency shifts $\Delta f(d_\perp) = f_j(d_\perp) - f_{j,\infty}$ at 29° tilt (43L, blue circles; 59L, red squares) and amplitude-scaled (×0.80) 19° tilt on 59L (amber triangles, $\delta_2 = 131.9 \pm 69.2$ nm), extending fivefold to sixfold beyond welded bulk 2H-$MoS_2$ Saint-Venant limits (dotted and dashed curves, 13.1 and 18.0 nm). (**D**) Anisotropic shear-lag scaling of normalized decay length $\delta_j/h_j$ versus effective boundary-layer shear modulus $C_{44}^{\mathrm{eff}}$ comparing exact orthotropic strip theory (solid black) and weak-shear scaling (dotted blue) across 29° 43L (0.69 GPa), 29° 59L (0.94 GPa), and 19° 59L (0.44 GPa) against welded bulk 2H-$MoS_2$ (19.0 GPa, green star). Vertical error bars denote ±1 block-bootstrap s.e.; horizontal bars denote 95% bootstrap confidence intervals.

## Elastodynamic synthesis of radiative damping and step compliance

To test whether avoided-crossing Lamb-wave radiation accounts for the vacuum cavity-$Q$ collapse—and to disentangle radiative damping from conservative boundary-layer slip—we performed matched flat-versus-stepped lossless 2D elastodynamic simulations under uniform *c*-axis thermoelastic excitation (Fig. 5 and Materials and Methods). Every time a layered plate compresses vertically during breathing motion, cross-plane Poisson coupling ($\sigma_{xx} = C_{13}\varepsilon_{zz}$) pushes outward horizontally. In an unstepped flat plate (Fig. 5A, top), every neighboring patch pushes back with equal and opposite horizontal stress; lateral forces cancel everywhere by translational symmetry, trapping the vertical $S_1$ cavity with negligible guided-wave emission (0.02% lateral energy flux; Fig. 5C, left) and uniformly high cavity $Q$ (Fig. 5D, dashed gray). Introducing the 16-layer step breaks this lateral force balance: the upper 16 sheets terminate at a traction-free vacuum riser ($\sigma_{xx} = 0$; Fig. 5A, bottom), creating an oscillating horizontal stress dipole right at $d_\perp = 0$ while unlocking the compliant shear-slip halo across the junction (Fig. 5B). Under identical uniform vertical excitation, the simulated 16-layer step launches intense 6.71-km/s $S_0$ Lamb wavepackets across the terrace—reproducing both the causal packet front and the slightly steeper individual hybridized phase crests observed in Fig. 3B (Fig. 5C, right, and fig. S6C)—radiates 11.6 to 21.0% of the near-step elastic energy laterally, and produces an ~88 to 90% near-step drop in cavity $Q$ across both welded-shear and slip-compliant steps (Fig. 5D, navy and crimson curves), closely reproducing our experimental 77 to 80% vacuum $Q$ collapse (with the ~10% larger fractional drop in the lossless model reflecting the absence of intrinsic anharmonic terrace damping that sets the experimental interior ceiling $Q_{j,\infty}$).

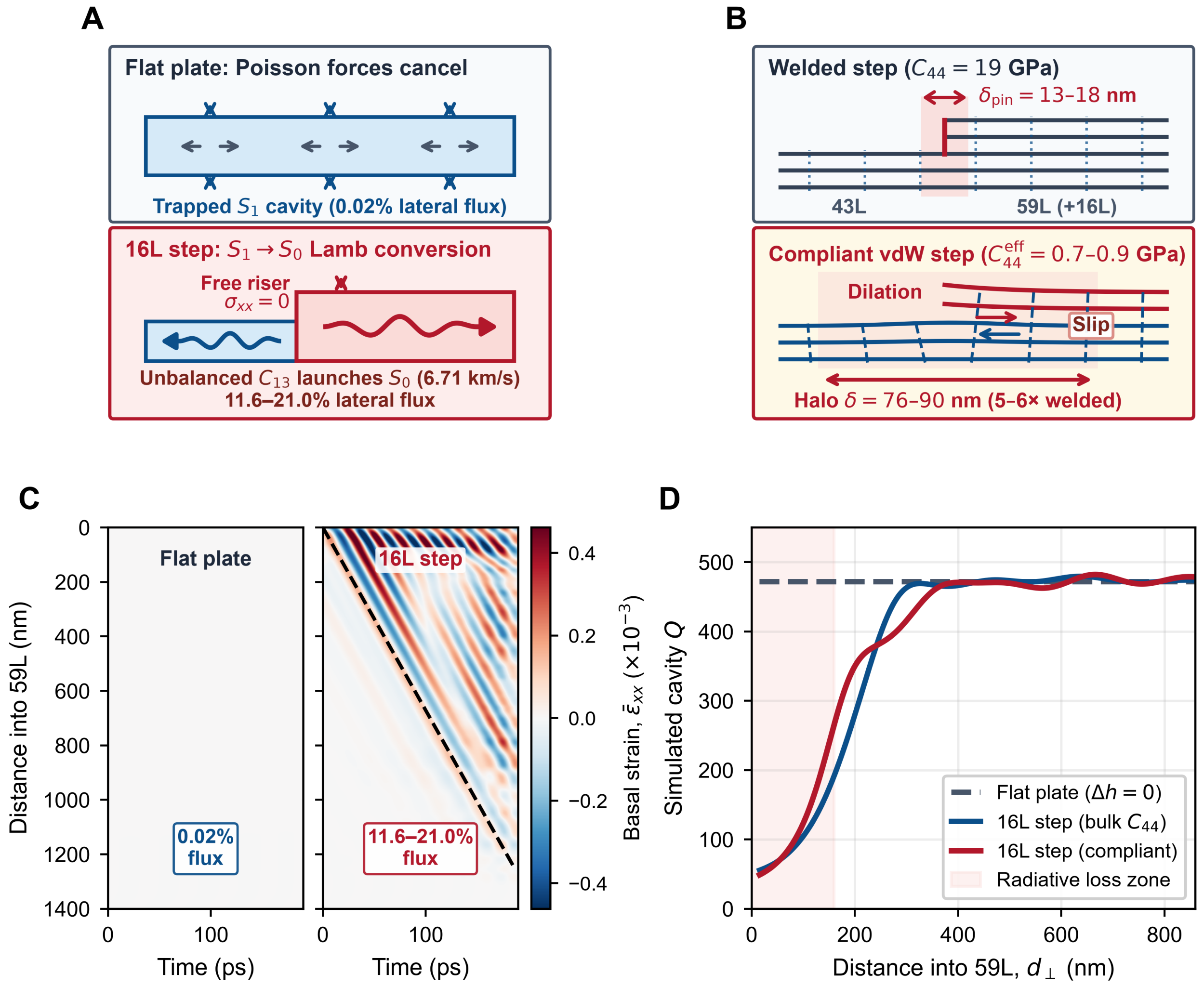

**Fig. 5. Unified 2D elastodynamic proof of broken-symmetry Lamb-wave radiation and compliant step mechanics.** (**A**) Symmetry mechanism of avoided-crossing $S_1 \rightarrow S_0$ conversion: lateral Poisson stresses ($\sigma_{xx} = C_{13}\varepsilon_{zz}$) cancel everywhere in an unstepped flat plate (top, trapping the vertical $S_1$ cavity), whereas the traction-free 16-layer step riser ($\sigma_{xx} = 0$, bottom) unbalances horizontal stress to launch $S_0$ Lamb waves. (**B**) Contrast between an ideally welded step ($C_{44}$ = 19 GPa, healing within $\delta_{\text{pin}}$ = 13 to 18 nm) and a slip- and dilation-compliant vdW step ($C_{44}^{\text{eff}}$ = 0.7 to 0.9 GPa, stretching the softening halo fivefold to sixfold to $\delta$ = 76 to 90 nm). (**C**) Lossless 2D elastodynamic space–time maps of depth-averaged basal strain $\bar{\varepsilon}_{xx}(d_\perp, t)$ on 59L under identical uniform vertical excitation, contrasting negligible radiation in the flat plate (left, 0.02% lateral energy flux) against intense 6.71-km/s $S_0$ Lamb-wave launching at the 16-layer step (right, 11.6 to 21.0% flux; black dashed guide marks $v_{S0}$). (**D**) Wavelength-smoothed 2D elastodynamic cavity quality factor $Q(d_\perp)$ on 59L showing uniform high $Q$ in the flat plate (dashed gray) versus an ~88 to 90% near-step radiative $Q$ collapse across both bulk-$C_{44}$ (navy) and slip-compliant (crimson) 16-layer steps.

**Table 1. Summary of multi-tilt 4D-UEM step-edge observables and continuum elastodynamic benchmarks across Step A.** Uncertainties denote ±1 block-bootstrap s.e. (with 95% confidence intervals in brackets); full multi-scan inventories and validation benchmarks are provided in tables S1 to S4.

| Physical Observable | Thin Terrace (43L, 26.4 nm) | Thick Terrace (59L, 36.3 nm) | Continuum Benchmark / Multi-Tilt Control |
| --- | --- | --- | --- |
| Terrace thickness $h_j$ (step $\Delta h$ = | 26.4 nm (43 ± 1 monolayers) | 36.3 nm (59 ± 1 monolayers) | Bulk *c*-axis cutoffs: 60.7 and |
| 9.8 nm, 16L) | | | 44.2 GHz (*10, 20*) |
| Interior cavity frequency $f_{j,\infty}$ (GHz) | 59.98 ± 0.06 | 43.25 ± 0.03 | 19° tilt: 57.43 ± 0.10 (43L), 41.82 ± 0.05 (59L) |
| Cavity quality factor $Q_j$: interior → near step | 146.6 → 34.0 (−77% at 127 nm) | 69.5 → 14.0 (−80% at 28 nm) | Optical suspended $MoS_2$: $Q \approx$ 55–150 (*16*); 19° & increased-mag: −27% to −91% |
| Near-step excess decay rate $\Delta\Gamma_j(d_0)$ [95% CI] ($ns^{-1}$) | 4.19 ± 0.61 [3.09, 5.35] | 7.59 ± 1.09 [5.69, 9.79] | Interior lifetimes $\tau_\infty$ = 778 ps (43L) and 511 ps (59L) |
| [0001] step-launched $S_0$ Lamb wave ($f$, phase speed $v_p$) | 43–44 GHz ($v_p$ = 8.0 km/s; Fwd/Back = 3.4×) | 42–43 GHz, $v_p$ = 7.80 km/s ($\lambda$ = 182 nm; Fwd/Back = 5.8×) | Packet front $v_{S0}$ = 6.71 km/s (Eq. 1); flat vs. stepped FDTD flux: 0.02% vs. 11.6–21.0% |
| Near-step frequency red-shift $\Delta f_j(d_0)$ (GHz) | 0.94 ± 0.16 (at $d_0$ = 127 nm) | 0.50 ± 0.11 (at $d_0$ = 39 nm) | Uncropped 43L ($d_\perp \geq 0$): 1.27 ± 0.17 GHz |
| Softening decay length $\delta_j$ [95% CI] (nm) | 76.2 ± 41.7 [36.2, 179.7] | 89.9 ± 42.7 [45.4, 208.0] | Welded bulk limit: 13.1 & 18.0 nm ($p$ = 0.001, 0.002); 19° 59L: 131.9 ± 69.2 nm |
| Effective boundary-layer shear $C_{44,j}^{\mathrm{eff}}$ [95% CI] (GPa) | 0.69 [0.12, 3.03] | 0.94 [0.18, 3.63] | Welded bulk $C_{44}$ = 19.0 GPa (*10*); slip stiffness $K_s$ = 1.2–1.6 GPa/nm |

## DISCUSSION

Together, our polarization-selective 4D-UEM measurements and elastodynamic modeling revise foundational 1D dissipation and welded-boundary models of 2D vdW nanomechanical resonators (*16–20*). In laterally uniform membranes suspended in vacuum—including rippled vdW ferroelectric flakes where static step lines remain passive and only standing modes are excited (*51*)—vertical breathing oscillations remain trapped because horizontal Poisson stresses cancel everywhere. Across an active surface step, unbalanced cross-plane Poisson stress at the unconfined riser resonantly scatters vertical $S_1$ cavity energy across the symmetry-forbidden $S_0$–$S_1$ avoided crossing (Eq. 1 and Fig. 3) into outgoing 6.7-km/s $S_0$ Lamb wavepackets, collapsing freestanding cavity $Q$ by ~80% within ~100 to 200 nm of the step (Figs. 2 and 5). Modeling realistic 2D acoustic cavities therefore requires augmenting intrinsic and substrate damping with an explicit step-boundary radiative loss channel,

$$Q_{\mathrm{j}}^{-1}(d_\perp) = Q_{\mathrm{j},\infty}^{-1} + Q_{\mathrm{j,step}}^{-1}(d_\perp) \qquad (3)$$

dominated by lateral guided-wave conversion. Importantly, combining multi-tilt imaging with lossless 2D elastodynamic modeling disentangles two boundary mechanisms long conflated across 2D nanomechanics and nanotribology: broken-symmetry radiative $S_1 \rightarrow S_0$ conversion drives the local vacuum $Q$ collapse without requiring hysteretic internal friction (Fig. 5D), whereas conservative interlayer shear-lag slip stretches the softened frequency halo over 76 to 90 nm (Fig.

4)—contributing additional inhomogeneous linewidth broadening only when diffraction-limited probes integrate across stepped or free-edged regions. Spatially averaging Eq. 3 across stepped flakes thus reconciles high terrace-interior quality factors ($Q \approx 70$ to 150) with lifetimes and phenomenological guided-wave losses inferred over micrometer optical spots (*7, 16, 17*) and yields a quantitative design rule for GHz–THz 2D optomechanical and quantum-acoustic devices: preserving intrinsic $Q > 100$ requires atomically flat terrace widths exceeding ~250 to 300 nm ($\gtrsim 3\delta_j$). Conversely, Eq. 1 provides a geometric phase-matching rule for harnessing natural or patterned surface steps as lithography-free nanoscale Lamb-wave transducers.

Simultaneously, observing symmetric 76- to 90-nm frequency-softening halos—fivefold to sixfold wider than welded bulk Saint-Venant limits (13 to 18 nm; Fig. 4)—demonstrates that step risers locally unlock tangential shear-lag slip and out-of-plane interlayer dilation across nearly a hundred nanometers. Expressed as an interfacial tangential slip stiffness across monolayer spacing $c_0 = 0.615$ nm, our inferred boundary-layer shear modulus ($C_{44}^{\mathrm{eff}} \approx 0.7$ to 0.9 GPa) corresponds to $K_s \approx C_{44}^{\mathrm{eff}}/c_0 \approx$ 1.2 to 1.6 GPa/nm, more than an order of magnitude softer than rigid bulk interlayer shear (30.9 GPa/nm) (*11, 12*). Microscopically, first-principles calculations on bilayer $MoS_2$ reveal intrinsic sliding barriers below 18 meV per unit cell (*39*)—comparable to structural superlubricity in vdW interfaces (*37, 38*) and far below metallic shear barriers (*32*)—while in situ electron microscopy observed basal-plane sliding in $MoS_2$ initiating near 25 MPa (*31*). Removing lateral covalent confinement across 16 terminated sheets at a free riser, combined with depth-discontinuous photothermal stress (*20*) and potential transient carrier softening (*40, 41*), naturally activates this compliant shear-slip halo (*32, 33*). Exploratory short-time windowing across the 222-ps post-pump record is statistically compatible with a quasi-stationary compliant halo at single-scan signal levels while hinting at possible late-time narrowing (section S6, fig. S7, and table S4), motivating future fluence-dependent studies of dynamic slip recovery.

Although demonstrated here in archetypal 2H-$MoS_2$, both governing mechanisms—Poisson-mediated $S_0$–$S_1$ avoided-crossing mode conversion controlled by dimensionless stiffness ratios (fig. S6A) and anisotropic Saint-Venant boundary stretching driven by high basal-to-shear stiffness ratios ($C_{11}/C_{44}^{\mathrm{eff}} \gg 1$)—are universal consequences of layered vdW bonding. Step-induced radiative $Q$ collapse, directional Lamb-wave emission, and extended slip-compliant step halos should therefore generalize broadly across transition-metal dichalcogenides, hexagonal boron nitride, graphite and multilayer graphene, twisted moiré heterostructures, and vdW ferroelectrics (*51*), establishing atomic-scale step engineering as a direct route to controlling nanoscale acoustic coherence and wave transport.

# MATERIALS AND METHODS

## Specimen preparation and thickness calibration

Freestanding multilayer 2H-$MoS_2$ flakes were mechanically exfoliated from a bulk single crystal (2D Semiconductors) onto freshly cleaved NaCl substrates (Ted Pella) using adhesive tape, rinsed in isopropyl alcohol, coated with a 4 wt % poly(methyl methacrylate) (PMMA) support layer in anisole (baked at 100°C for 10 min), float-transferred in deionized water onto a 2000-mesh copper transmission electron microscopy grid (Ted Pella, G2000HS; ~6.5-μm open windows), and washed repeatedly in acetone to remove PMMA and salt residues (*20, 43, 45*). Terrace thicknesses across Step A—43 ± 1 monolayers ($h_1$ = 26.4 nm; bulk cutoff 60.7 GHz) and 59 ± 1 monolayers ($h_2$ = 36.3 nm; bulk cutoff 44.2 GHz; 16-layer step height $\Delta h$ = 9.8 nm at monolayer spacing $c_0$ = 0.615 nm)—follow Ref. (*20*) using bulk 2H-$MoS_2$ density $\rho$ = 5.06 g/cm$^3$ and out-of-plane stiffness $C_{33}$ = 52.0 GPa ($v_{\mathrm{c}}$ = 3.21 km/s) (*10*). Propagating the 1.2 to 2.1% offset between measured interior frequencies ($f_{1,\infty}$ = 59.98 GHz, $f_{2,\infty}$ = 43.25 GHz) and nominal bulk cutoffs shifts inferred $C_{44}^{\mathrm{eff}}$ values by ≤4.2% and welded decay limits $\delta_{\mathrm{j,pin}}$ by <0.4 nm, while the theoretical $S_0$ sheet velocity ($v_{\mathrm{S0}}$ = 6.71 km/s; Eq. 1) is strictly independent of plate thickness.

## Four-dimensional ultrafast electron microscopy

Stroboscopic 4D-UEM imaging was performed at 200 kV on a femtosecond transmission electron microscope (FEI Tecnai Femto) equipped with a truncated 100-μm $LaB_6$ cathode, a 40-μm centered bright-field objective aperture, and a 16-bit CMOS camera (Gatan OneView) (*20, 22*). Femtosecond pulses (1030 nm, 240-fs full width at half maximum [FWHM], 20-kHz repetition rate; Light Conversion PHAROS) were frequency-doubled to 515 nm to photoexcite the specimen in situ (120-μm FWHM Gaussian spot, absorbed fluence 1.4 mJ/cm$^2$) and frequency-quadrupled to 258 nm to generate ~1-ps photoelectron probe packets (~100 electrons per packet) (*20*). Seven raw Gatan DigitalMicrograph (.dm3, 32-bit floating-point, 1024 × 1024 pixels) image series were acquired across Step A on the same freestanding crystal (full scan inventory in section S1 and table S1): (i) the primary sequential 29°-tilted series (5.51 nm/pixel, 30-s exposure, −18 to +222 ps in 1.0-ps steps, 241 frames), (ii and iii) two randomized delay-order 29°-tilted control series (5.51 nm/pixel, 241 frames each), (iv and v) two increased-magnification 29°-tilted series (3.81 nm/pixel, 20-s exposure, −28 to +221 ps, 250 frames each), (vi) a 19°-tilted bright-field series (8.51 nm/pixel, 45-s exposure,

−18 to +222 ps, 239 frames linearly interpolated across two skipped delays onto a 1.0-ps grid), and (vii) a 0° [0001] zone-axis series (8.51 nm/pixel, 20-s exposure, −8 to +192 ps, 200 unique delays interpolated across one skipped delay onto a 1.0-ps grid).

## Image registration and step-normal coordinate extraction

Raw detector frames were dark-subtracted and despiked (>6 median absolute deviations). To remove slow thermal specimen drift without attenuating gigahertz bend-contour oscillations or introducing multi-pass interpolation blur, sub-pixel frame shifts were measured against a pre-pump ($t < -2$ ps) reference via band-limited, 20×-upsampled 2D Fourier phase correlation, Gaussian-smoothed strictly along chronological hardware acquisition order ($\sigma_{\mathrm{acq}} = 6.0$ steps; section S1 and fig. S1, A and B), and applied in a single cubic-spline pass with trimmed-mean beam normalization. The crystallographic Step A riser ($d_\perp = 0$) was located on pre-pump bright-field averages by robust Theil–Sen regression of transverse intensity-gradient minima. Every pixel within contour-tracked 3D corridors $I(s, w, t)$ was projected onto exact perpendicular distance $d_\perp \geq 2.0$ nm from the riser, lightly smoothed along contour arc $s$ ($\sigma_{\mathrm{s}} = 0.6$ strips), and aligned transversely across $w$ strictly on pre-pump ($t < -2$ ps) frames. On the 0° [0001] zone-axis series, continuous dark Bragg bend contours crossing Step A were tracked across $d_\perp$ on an 8.51-nm step-normal grid (270-nm transverse width sampled parallel to the Step A tangent up to $d_\perp = 1.13$ μm on 43L and 2.20 μm on 59L) and demodulated row by row using the pre-pump transverse intensity gradient ($-\partial I_0/\partial w$) weighted by post-pump 25- to 52-GHz dynamic amplitude so opposing contour flanks add constructively (section S5).

## Time-domain ring-down and diffraction-invariance analysis

Local ring-down quality factors $Q_{\mathrm{j}}(d_\perp) = \pi f_{\mathrm{j}}/\Gamma_{\mathrm{j}}$ were extracted on contour strips with spectral signal-to-noise ratio (SNR) ≥ 3.0 (≥1.45 for 3.81-nm/pixel 20-s series to match per-pixel electron dose on damped near-step strips) by projecting sign-aligned leading narrowband spatial singular vectors $u_1(w)$ onto broadband high-pass (>18 GHz) and unfiltered linear-baseline strip matrices and fitting post-excitation waveforms ($t \in [14, 215]$ ps; positivity floor $\Gamma_{\mathrm{min}} = 0.20$ $\mathrm{ns}^{-1}$) to damped cosines (section S3 and fig. S4). Asymmetric ±1 s.e. quality-factor intervals $[\pi f_{\mathrm{j}}/(\Gamma_{\mathrm{j}} + \sigma_{\Gamma,\mathrm{j}}), \pi f_{\mathrm{j}}/\mathrm{max}(\Gamma_{\mathrm{j}} - \sigma_{\Gamma,\mathrm{j}}, \Gamma_{\mathrm{min}})]$ were propagated directly from nonlinear least-squares decay-rate uncertainties $\sigma_{\Gamma,\mathrm{j}}$ (Fig. 2B). For multi-tilt and multi-magnification comparisons (Fig. 2D), strip decay rates were averaged within 90- to 145-nm step-distance bins via inverse-variance weighting (scaling bin standard errors by $\mathrm{max}(1, \chi_\nu)$ for within-bin dispersion, restricting 19° 43L to $d_\perp \leq 545$ nm away from the outer vacuum edge, and marking $Q > 250$ [$\Gamma \lesssim 0.55$ $\mathrm{ns}^{-1}$, <11% amplitude decay across 201 ps] as the finite-window resolution ceiling). Dynamical diffraction invariance was verified across 50-trial paired Monte Carlo rocking-curve forward models, exact-pipeline welded-truth false-positive controls, and 17 signal-processing variant sweeps on unsmoothed pre-pump contours (section S3, fig. S3, and tables S2 and S3).

### Zone-axis dispersion, Rayleigh–Lamb theory, and 2D stepped-plate modeling

Experimental [0001] space–time wavefields were zero-phase high-pass filtered (>18 GHz, unsmoothed along $d_\perp$), 2D Hann-windowed over $t \geq 0$, and zero-padded onto a $1024 \times 1024$ Fourier grid to separate outgoing ($+d_\perp$) and incoming ($-d_\perp$) directional dispersion spectra, while band-pass filtered (25 to 52 GHz) wavefields were lightly smoothed along $d_\perp$ ($\sigma_{\mathrm{d}} = 10.2$ nm) for space–time wavefront visualization (Fig. 3 and movie S2). Exact guided-wave dispersion branches, group velocities, and basal polarization fractions of traction-free orthotropic 2H-$MoS_2$ plates were computed via 28-node Chebyshev–Gauss–Lobatto spectral collocation across thickness $z \in [-h_{\mathrm{j}}/2, +h_{\mathrm{j}}/2]$ (*10, 52, 53*) (section S5 and fig. S6, A and B). Coupled 2D wave propagation across the 43L/59L step and a matched unstepped 59L/59L flat-plate control was simulated on a conservative Virieux staggered velocity–stress grid (vertical step 0.615 nm, lateral step 3.0 nm, time step 0.025 ps, energy-closure error $\leq 0.30\%$) under spatially uniform *c*-axis thermoelastic prestress (38-nm optical penetration depth, zero initial horizontal stress; Fig. 5, C and D, section S5, and fig. S6C).

### Boundary-layer frequency profiling and orthotropic strip inversion

Post-pump pixel traces ($t \geq 0$) were mean-subtracted, Hann-windowed, and zero-padded ($N_{\mathrm{FFT}} = 16{,}384$). Variance-weighted strip spectra yielded peak frequency centroids fitted across strips with SNR $\geq 3.2$ to Eq. 2 by SNR-weighted nonlinear least squares. Spatial uncertainties ($\pm 1$ s.e. and 95% confidence intervals) were evaluated via 1000-replicate moving-block bootstraps (block length 4 strips $\approx 44$ nm) and inverted through the exact *z*-even orthotropic Saint-Venant traction-free strip determinant $D_{\mathrm{even}} = 0$ (*34–36*) to obtain $C_{44,\mathrm{j}}^{\mathrm{eff}}$, supplemented by nested block-bootstrap *F*-tests against welded bulk limits (13.1 and 18.0 nm) and variable-$C_{44}$ boundary-value differential equation comparisons (section S2 and fig. S2). Exploratory short-time sliding-window profiles and taper-overlap null tests are detailed in section S6, fig. S7, and table S4.

# ACKNOWLEDGMENTS

During the preparation of this manuscript, the authors used AI-assisted tools (Google Gemini/Antigravity and Undermind) to assist with Python script development, technical consistency auditing, and text editing. No generative AI was used to synthesize or alter experimental images, figures, or data; all figures and movies were rendered deterministically from the underlying data and numerical solvers using the provided Python scripts, and the authors reviewed and verified all code, analyses, and text and take full responsibility for the content of the publication.

**Funding:** This material is based on work supported by the U.S. Department of Energy, Office of Science, Office of Basic Energy Sciences under Award No. DE-SC0023708 (multi-tilt elastodynamic analysis, continuum and FDTD modeling, and synthetic diffraction validation) and by the National Science Foundation under Grant No. DMR-1654318 (4D-UEM measurements), with partial support from the University of Minnesota Materials Research Science and Engineering Center (MRSEC) under NSF Award No. DMR-2011401 and a Louise T. Dosdall Fellowship (to Y.Z.).

**Author contributions:** Conceptualization: D.J.F. and Y.Z. Experimental 4D-UEM methodology and data acquisition: Y.Z. and D.J.F. Multi-dataset calibration, continuum elastodynamic and Rayleigh–Lamb modeling, and statistical analysis: Y.Z., S.A.S., and D.J.F. Synthetic diffraction-contrast forward modeling and SVD invariance validation: S.A.S. and D.J.F. Supervision and funding acquisition: D.J.F. Writing—original draft, review, and editing: Y.Z., S.A.S., and D.J.F.

**Competing interests:** The authors declare that they have no competing interests.

**Data and materials availability:** All data needed to evaluate the conclusions in the paper are present in the paper and/or the Supplementary Materials. Supplementary Movies S1 and S2 and standalone Python analysis, 2D coupled stepped-plate FDTD, synthetic forward-modeling, figure-generation, and movie-generation scripts, together with all raw Gatan .dm3 micrograph archives, calibrated 3D space–space–time .npz checkpoints, and quantitative JSON/CSV summary tables, are staged for open public release in the Data Repository for the University of Minnesota (DRUM) upon publication and are available from the corresponding author upon request.

# Supplementary Materials for

# Nanoscale quality-factor collapse and avoided-crossing phonon conversion at a van der Waals step

Yichao Zhang, Swarit Ahmed Shadman, David J. Flannigan*

*Corresponding author. Email: flan0076@umn.edu

**This PDF file includes:**

Supplementary Text (Sections S1 to S6)
Figs. S1 to S7
Tables S1 to S4
Legends for Movies S1 and S2 and Data S1
References (54 to 58)

**Additional Supplementary Files (described in Legends below; staged for open release in UMN DRUM):**

Movies S1 and S2
Data S1 (Standalone Python Analysis & Simulation Scripts)

# Section S1. Raw .dm3 Calibration, Acquisition-Order Shift Smoothing, and Multi-Scan Inventory

All quantitative results were derived from raw Gatan DigitalMicrograph (.dm3, little-endian 32-bit IEEE floating-point, $1024 \times 1024$ pixels) detector frames after pixelwise 2D dark-reference subtraction (Noise_*.dm3) and $6\sigma_{\mathrm{MAD}}$ $3 \times 3$ median despiking (0.01 to 0.08% of pixels). Isotropic pixel scales and per-frame detector exposures were verified from .dm3 ImageData.Calibrations.Dimension and Acquisition metadata tags across seven within-specimen scan series on Step A (Table S1): 5.51329 nm/pixel (30.0-s exposure/frame) for 20190531 Runs 4, 6, and 7 (29° tilt; 241 acquired frames on $t \in [-18, +222]$ ps), 3.80589 nm/pixel (20.0-s exposure/frame) for 20190614 Runs 6 and 7 (29° increased-magnification tilt; 250 acquired frames on $t \in [-28, +221]$ ps), 8.50840 nm/pixel (45.0-s exposure/frame) for 20190710 Run 1 (19° tilt; 239 acquired frames interpolated across skipped delays +72 and +110 ps onto the 241-point 1.0-ps grid), and 8.50840 nm/pixel (20.0-s exposure/frame) for 20190521 Run 7 (0° [0001] zone axis; 201 raw frames yielding 200 unique delays after averaging one duplicate delay, interpolated across skipped delay +183 ps onto the 201-point 1.0-ps grid). Direct bulk-$v_{\mathrm{c}}$ inversion of the primary interior asymptotes ($f_{1,\infty} = 59.98 \pm 0.06$ GHz, $f_{2,\infty} = 43.25 \pm 0.03$ GHz) gives $h_1^{\mathrm{eq}} = 26.72$ nm (43.45L) and $h_2^{\mathrm{eq}} = 37.06$ nm (60.26L); propagating $h_1 \in [26.4, 26.72]$ nm and $h_2 \in [36.3, 37.06]$ nm shifts $C_{44}^{\mathrm{eff}}$ by only +2.4% ($0.690 \rightarrow 0.707$ GPa) and +4.2% ($0.938 \rightarrow 0.978$ GPa) and shifts $\delta_{\mathrm{j,pin}}$ by $<0.39$ nm.

During multi-hour acquisition, slow thermal specimen drift (15 to 45 nm) is superposed on sub-pixel bend-contour oscillations (raw shift RMS 1.35 to 5.06 nm). Smoothing band-limited ($f_{\mathrm{cut}} = 0.05$ cycles/pixel), 20×-upsampled Fourier phase-correlation shifts along .ulg hardware step index $a_{\mathrm{i}}$ with an irregular-step Gaussian kernel $K_{\mathrm{ij}} \propto \exp[-(a_{\mathrm{i}} - a_{\mathrm{j}})^2/(2\sigma_{\mathrm{acq}}^2)]$ ($\sigma_{\mathrm{acq}} = 6.0$ steps; ~6.0 min at the measured ~60-s cadence of 5-31 Run 7) before one cubic-spline (order = 3) resampling pass (register_raw_dm3_stacks.py and clean_wallclock_drift_all_stacks.py) attenuates gigahertz components of the applied translation trajectory (Fig. S1, A and B). Using the single-sided Hann coherent-gain amplitude convention $A(f) = (2/\sum_{\mathrm{n}} w_{\mathrm{n}})|\sum_{\mathrm{n}} w_{\mathrm{n}} \Delta x_{\mathrm{detrend}}(t_{\mathrm{n}}) \exp(-\mathrm{i}2\pi f t_{\mathrm{n}})|$ over post-pump frames ($t \geq 0$, $N = 223$), acquisition-step smoothing reduces the maximum 35-to-70-GHz shift amplitude on sequential 5-31 Run 7 (where 1 step = 1.0 ps) from 6.80 to 2.04 nm in $x$ (3.3× reduction near 43 GHz and >12× near 60 GHz) and from 1.68 to 0.85 nm in $y$. On pre-pump bright-field averages, Theil–Sen regression of fine-scale transverse intensity-gradient extrema (extract_raw_dm3_multi_dataset_rois.py) locates the Step A riser $y_{\mathrm{step}}(x) = y_0 + m_{\mathrm{step}}x$ ($y_0 = 585.06$ px, $m_{\mathrm{step}} = -0.3885$ on 5-31 Run 7; signed-gradient riser fit $y_0 = 230.36$ px, $m_{\mathrm{step}} = -0.10023$, residual

MAD = 1.87 px = 15.9 nm on [0001] 5-21 Run 7). On 43L, uncropped profiling from $d_\perp = 0$ shows a nonmonotonic near-step perturbation zone ($d_\perp < 125$ nm) with a local minimum of 58.78 GHz near $d_\perp = 61$ to 72 nm and an inflection near 95 to 120 nm (Fig. S1C); analyzing the monotonic outer ROI 1 domain ($d_\perp \geq 125$ nm, first strip $d_0 = 126.8$ nm; OLS SE = 19.1 nm, 99% CI 29.2 to 326.0 nm, $R^2 = 0.582$) gives $\delta_1 = 76.2 \pm 41.7$ nm (free damping decay $\delta_{\Gamma,1} = 75.0$ nm [95% CI, 41.5 to 145.2 nm]; $\Delta\mathrm{BIC} = \mathrm{BIC}_{\mathrm{free}} - \mathrm{BIC}_{\mathrm{locked}} = +4.09$; unfiltered linear-baseline $Q_1$: $309.8 \rightarrow 38.5$ at 127 nm, onset $\Delta\Gamma_1 = 4.22 \pm 0.51$ $\mathrm{ns}^{-1}$), whereas fitting all strips $d_\perp \geq 0$ gives $f_{1,\infty} = 60.14 \pm 0.13$ GHz, $\Delta f_1 = 1.27 \pm 0.17$ GHz, and $\delta_{1,\mathrm{full}} = 247.8 \pm 81.9$ nm ($Q_1$: $317.5 \rightarrow 30.9$, −90%). On 59L (OLS SE = 18.5 nm, 99% CI 34.5 to 311.5 nm, $R^2 = 0.637$, riser-extrapolated $A_2 = 0.77 \pm 0.36$ GHz and $\Delta\Gamma_2 = 10.31 \pm 1.48$ $\mathrm{ns}^{-1}$; unfiltered $Q_2$: $68.7 \rightarrow 15.2$, onset $\Delta\Gamma_2 = 6.79 \pm 0.87$ $\mathrm{ns}^{-1}$), free damping fitting gives $\delta_{\Gamma,2} = 172.6$ nm (95% CI, 112.3 to 282.5 nm; $\Delta\mathrm{BIC} = -11.47$, favoring a broader damping halo than locked $\delta_2 = 89.9$ nm).

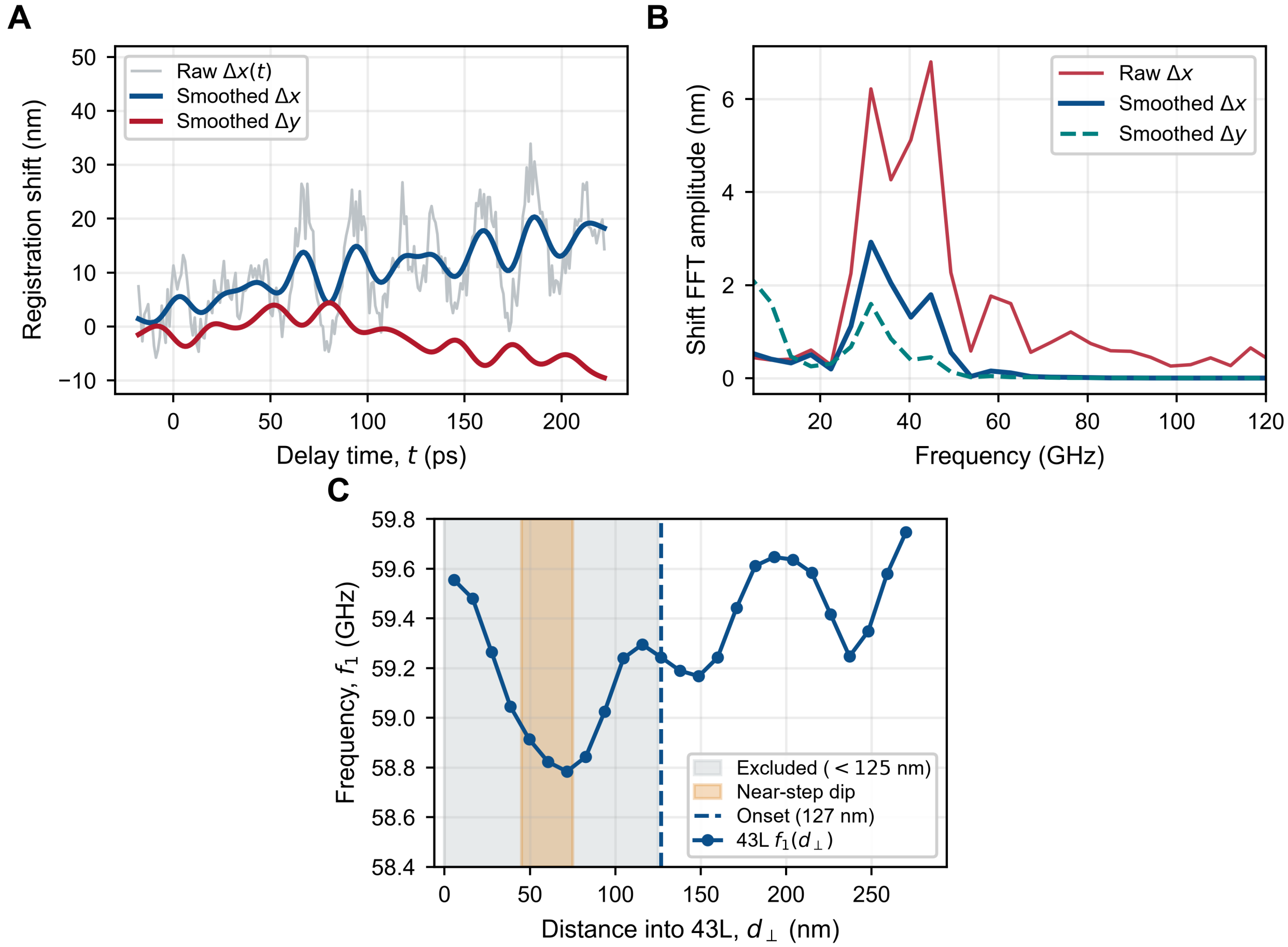

**Fig. S1. Single-pass acquisition-order shift smoothing and uncropped near-step 43L profile.** (**A**) Unfiltered phase-correlation shifts $\Delta x(t)$ (gray) and .ulg acquisition-step Gaussian-smoothed shifts $\Delta x$, $\Delta y$ ($\sigma_{\mathrm{acq}} = 6.0$ steps; solid navy and crimson) assigned to pump–probe delay frames on sequential 5-31 Run 7 (1 step = 1.0 ps). (**B**) Linearly detrended, single-

sided Hann coherent-gain Fourier amplitude spectra ($2/\sum w_n$ convention, $t \geq 0$) of raw versus smoothed shifts on 5-31 Run 7, showing reduction of maximum 35-to-70-GHz shift-trajectory amplitude from 6.80 to 2.04 nm in $x$ (0.85 nm in $y$). (**C**) Uncropped 43L spatial frequency profile from $d_{\perp} = 0$ showing the excluded <125-nm zone (gray), prominent 45-to-75-nm dip (amber), and first retained ROI 1 strip ($d_0 = 127$ nm, dashed line).

**Table S1. Inventory of within-specimen Gatan .dm3 (32-bit floating-point) 4D-UEM scan series analyzed across Step A.**

| Dataset ID | Tilt / Zone | Scale (nm/px) | Acquired Frames (Exp., Order) | Key Step-Edge Quantitative Observables |
| --- | --- | --- | --- | --- |
| 2019-05-31 Run 7 | 29° tilted BF | 5.5133 | 241 (30 s, 1.0 ps, seq.) | Primary: ROI 1 $\delta_1 = 76.2 \pm 41.7$ nm, ROI 2 $\delta_2 = 89.9 \pm 42.7$ nm; separate Left-43L sector $f_{\infty} = 60.70 \pm 0.06$ GHz |
| 2019-05-31 Run 4 | 29° tilted BF | 5.5133 | 241 (30 s, 1.0 ps, rand.) | Randomized delay control: $f_{1,\infty} = 60.27 \pm 0.13$ GHz (+0.29 vs. Run 7), $f_{2,\infty} = 43.25 \pm 0.19$ GHz (0.00) |
| 2019-05-31 Run 6 | 29° tilted BF | 5.5133 | 241 (30 s, 1.0 ps, rand.) | Second randomized control: $Q_1$ drops 29.6→19.1 (−36%) toward step |
| 2019-06-14 Run 7 | 29° increased-mag BF | 3.8059 | 250 (20 s, 1.0 ps, seq.) | 1.45× finer scale: straight contours; $Q_2$ drops 155.1→68.9 (L2, −56%) & 53.3→20.5 (R2, −62%) |
| 2019-06-14 Run 6 | 29° increased-mag BF | 3.8059 | 250 (20 s, 1.0 ps, seq.) | Second increased-mag scan: $Q_1$ drops 113.4→77.0 (−32%), $Q_2$ drops 81.7→30.1 (−63%) |
| 2019-07-10 Run 1 | 19° tilted BF | 8.5084 | 239 acq. → 241 grid (45 s) | Multi-tilt control: $\delta_1 = 137.5 \pm 115.7$ nm, $\delta_2 = 131.9 \pm 69.2$ nm [95% CI 67.8, 380.0] ($C_{44,2}^{\mathrm{eff}} = 0.44$ [0.05, 1.64] GPa); $Q$ −73% to −91% |
| 2019-05-21 Run 7 | 0° [0001] zone | 8.5084 | 201 raw → 200 unique (20 s) | Basal-sensitive contrast: $+d_{\perp}$ guided waves (42–43 GHz, packet front 6.71 nm/ps, phase $v_p = 7.80$ nm/ps, Fwd/Back = 5.82) |

## Section S2. Orthotropic Strip Roots, Variable-Modulus BVP ODE, Nested F-Tests, and Coupled FDTD Recovery

For a semi-infinite 2H-$MoS_2$ strip ($x = d_{\perp} \geq 0$, $|z| \leq h_j/2$; $C_{11} = 238$, $C_{12} = 54$, $C_{13} = 23$, $C_{33} = 52.0$, $C_{44} = 19.0$ GPa (*10*)) with reduced plane-strain compliances $\beta_{11} = (C_{11} - C_{13}^2/C_{33})^{-1}$, $\beta_{33} = C_{11}/(C_{11}C_{33} -$ $C_{13}^2$), $\beta_{13} = -(C_{13}/C_{33})\beta_{11}$, and $\beta_{44} = (C_{44}^{\text{eff}})^{-1} + 2\beta_{13}$, $\beta_{44}^2 > 4\beta_{11}\beta_{33}$ holds throughout $C_{44}^{\text{eff}} \in (0, 40]$ GPa under both plane strain and generalized plane stress. The Airy stress biharmonic roots $q_{1,2} = (u_\pm)^{1/2}$ with $u_\pm = [\beta_{44} \pm (\beta_{44}^2 - 4\beta_{11}\beta_{33})^{1/2}]/(2\beta_{11})$ and the smallest positive root $z_{\text{h}} = h_{\text{j}}/(2\delta_{\text{even}})$ of the *z*-even traction-free determinant $D_{\text{even}}(z_{\text{h}}) = q_1 \sin(q_1 z_{\text{h}}) \cos(q_2 z_{\text{h}}) - q_2 \sin(q_2 z_{\text{h}}) \cos(q_1 z_{\text{h}}) = 0$ (*34–36*) reduce in the weak-shear limit ($C_{44}^{\text{eff}} \ll C_{11}$) to

$$u_+(C_{44}^{\text{eff}}) = [\beta_{44} + (\beta_{44}^2 - 4\beta_{11}\beta_{33})^{1/2}] / (2\beta_{11}), \quad \delta_{\text{j}} / h_{\text{j}} \approx (u_+)^{1/2} / (2\pi) \qquad \text{(S1)}$$

giving welded bulk limits $\delta_{1,\text{pin}} = 13.09$ nm (13.73 nm weak-shear) on 43L and $\delta_{2,\text{pin}} = 17.99$ nm (18.88 nm weak-shear) on 59L (shifting by <1.4 nm under plane stress). On normalized depth $\eta = 2z/h_{\text{j}} \in [-1, +1]$, the fundamental breathing strain-energy profile $K(\eta) = \cos^2(\pi\eta/2) = [1 + \cos(\pi\eta)]/2$ has kernel-normalized overlap $\int_{-1}^{1} K(\eta) \cos(\pi\eta)\, \mathrm{d}\eta / \int_{-1}^{1} K(\eta)\, \mathrm{d}\eta = 1/2$ with the even basis $\cos(\pi\eta)$ and 0 with odd $\sin(\pi\eta)$ (Fig. S2A), motivating selection of the *z*-even strip branch as our reference model. Using identical onset parameterizations $f(d_\perp) = f_\infty - A_{\text{on}} \exp[-(d_\perp - d_0)/\delta]$ ($A_{\text{on}} \in [0, 10]$ GHz, $\delta \in [8, 380]$ nm), strictly nested *F*-tests fixing $\delta = \delta_{\text{j,pin}}$ yield $F = 53.86$ ($N = 59$ strips, asymptotic $p = 9.5 \times 10^{-10}$; 1000-replicate fitted-null block-bootstrap: 0/1000 draws $\geq F_{\text{obs}}$, $p = 0.0010$) on 43L and $F = 38.74$ ($N = 77$ strips, asymptotic $p = 2.6 \times 10^{-8}$; fitted-null block-bootstrap: 1/1000 draws $\geq F_{\text{obs}}$, $p = 0.0020$) on 59L; transforming all 1000 free-model bootstrap draws through $D_{\text{even}} = 0$ (0/1000 failed inversions) yields $C_{44,1}^{\text{eff}} = 0.69$ GPa (95% CI, 0.12 to 3.03 GPa; 99% CI, 0.04 to 4.60 GPa) and $C_{44,2}^{\text{eff}} = 0.94$ GPa (95% CI, 0.18 to 3.63 GPa; 99% CI, 0.08 to 6.17 GPa).

To compare a constant boundary-layer scale ($k = 3$: $f_\infty$, $A_{\text{on}}$, $\delta$) against a spatially healing shear profile $C_{44}(d_\perp) = C_{44,\text{bulk}} - (C_{44,\text{bulk}} - C_{44,0}) \exp[-(d_\perp - d_0)/L_{\text{heal}}]$ ($k = 4$), step2_script_a_q_and_ode.py solves the variable-coefficient boundary-value ODE

$$\mathrm{d}^2 g/\mathrm{d}d_\perp^2 - [\delta_{\text{even}}(C_{44}(d_\perp))]^{-2}\, g(d_\perp) = 0, \quad g(d_0) = 1, \quad g'(d_{\text{end}}) + g(d_{\text{end}})/\delta_{\text{j,pin}} = 0 \qquad \text{(S2)}$$

on $d_\perp \in [d_0, 1800\text{ nm}]$ (step 0.5 nm), where $\delta_{\text{even}}(C_{44}) \approx (h_{\text{j}}/2\pi)(u_+)^{1/2}$ reproduces the uniform exponential to within $9.0 \times 10^{-6}$ GHz when $C_{44}$ is constant. Evaluating both models on identical strip subsets ($N = 59$ and 77, SNR $\geq 3.2$), SNR weights $\sigma_{\text{i}} = 1/\max(\text{SNR}_{\text{i}}, 2.5)$, and profiled Gaussian log-likelihoods $\text{BIC} = N \ln(\text{WRSS}/N) + k \ln(N)$ (*54*) gives $\Delta\text{AIC} = +3.27$, $\Delta\text{BIC} = +5.35$ on 43L and $\Delta\text{AIC} = +5.93$, $\Delta\text{BIC} = +8.27$ on 59L (Fig. S2B; lag-1 effective-sample-size scaling gives $\Delta\text{BIC}_{\text{eff}} = +2.13$ and $+2.37$). Finally, in 2D coupled 43L/59L Virieux FDTD simulations (simulate_stepped_plate_elastodynamics.py, discrete energy-closure error 0.29 to 0.30%), purely harmonic coupling with uniform $C_{33}$ slightly blue-shifts 59L (+0.03 GHz) and gives $\delta_{\text{dyn},1} = 9.9$ nm on $d_\perp \geq 125$ nm, whereas prescribing $\Delta C_{33}(x)/C_{33} = -0.072 \exp(-|x|/\delta_{SV})$ (~3.67% local cutoff decrease) yields dynamic strain centroid lengths $\delta_{dyn,1} = 48.5$ nm ($d_\perp \geq 125$ nm; 54.7 nm for $d_\perp \geq 12$ nm) and $\delta_{dyn,2} = 59.2$ nm when $\delta_{SV} = 47.8$ and 65.6 nm ($C_{44} = 1.75$ GPa), confirming conditional profile recovery across the coupled dynamic step.

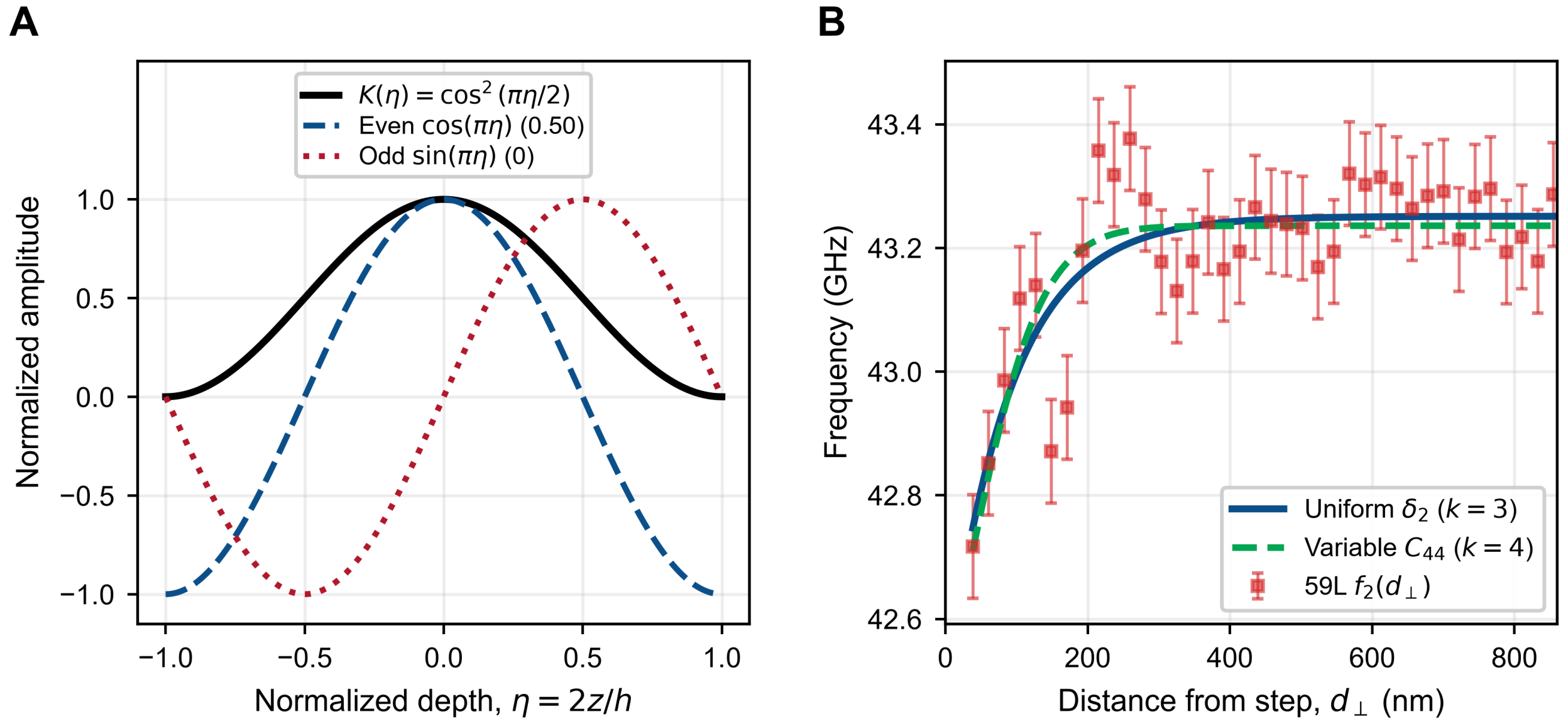

**Fig. S2. Breathing-kernel parity overlap and extended-mesh variable-$C_{44}(d_\perp)$ BVP ODE comparison.** (**A**) Fundamental breathing strain-energy kernel $K(\eta) = \cos^2(\pi\eta/2)$ on $\eta = 2z/h \in [-1, +1]$ compared with the unscaled even basis $\cos(\pi\eta)$ (kernel-normalized overlap $\int Kg/\int K = 0.50$) and odd basis $\sin(\pi\eta)$ (overlap = 0). (**B**) Common-likelihood comparison on 59L (plotted every 2nd strip with residual RMS bars, 0.08 GHz) between the uniform exponential fit ($k = 3$, $\delta_2 = 89.9$ nm) and variable-$C_{44}(d_\perp)$ BVP Eq. S2 ($k = 4$; $\Delta BIC_{ODE-exp} = +8.27$).

## Section S3. SVD Diffraction Demodulation, Synthetic Rocking-Curve Controls, and Q-Estimator Response

Across a dark extinction bend contour $I_0(w)$, uniform *c*-axis breathing shifts the Bragg condition laterally by $\Delta w(t)$, producing $\Delta I(w, t) \approx -(\partial I_0/\partial w)\Delta w(t) + (1/2)(\partial^2 I_0/\partial w^2)\Delta w(t)^2$ (Fig. S3A). Rank-1 SVD of each strip's valid-pixel narrowband spatiotemporal matrix $\Delta I(w, t) = \sum_k \sigma_k u_k(w) v_k^T(t)$ (sign-aligned along $d_\perp$) tracks the antisymmetric rocking-curve gradient (Fig. S3B), capturing $s_1^2 = 91.3\%$ of narrowband energy across valid outer-43L strips (88.2% with $r = 0.715$ against smoothed $-\partial I_0/\partial w$ at $d_\perp = 281$ nm) and 88.7% on 59L. Paired 50-trial Monte Carlo synthetic stacks $I_{syn}(d_\perp, w, t)$ (50/50 converged in every regime) on unsmoothed pre-pump contours $I_0(d_\perp, w)$ of 5-31 Run 7 ROI 1 ($d_\perp \geq 125$ nm; $a_{rock} = 2.14$ px = 11.8 nm) and ROI 2 ($d_\perp \geq 0$ nm; $a_{rock} = 3.42$ px = 18.9 nm) across linear slope coupling (Regime A), quadratic curvature (Regime $B_{quad}$), exact cubic-spline displacement $I_0(w - \Delta w)$ (Regime $B_{spline}$), and full corruption (+1.0-px drift + $s_2^2 = 7.6$ to 10.3% rank-2 mode mixing;

Regime C) show negligible paired nonlinear contrast bias $B_{\text{spline}} - A = -0.53$ nm (43L) and $+0.78$ nm (59L), and net Regime C offsets of $-0.34$ and $+8.93$ nm relative to injected soft truths (76.24 and 89.86 nm; Fig. S3C and Table S3). Across 17 correlated signal-processing variants (Fig. S3D and Table S2), recovered softening lengths span medians [IQRs] of 76.2 [66.4, 76.9] nm on 43L and 89.9 [88.5, 90.2] nm on 59L.

Executing 50-trial Welded/Pinned-Truth Regime C controls through the identical primary extract_f_and_optionA_q + fit_exponential_softening pipeline (50/50 converged) across all relevant domains yields (Fig. S3C and Table S3): (i) on 43L ROI 1 ($d_\perp \geq 125$ nm) with an onset-pinned shift ($A_{\text{on}} = 0.94$ GHz at $d_0 = 126.8$ nm, $\delta_{1,\text{pin}} = 13.09$ nm), $18.84 \pm 4.15$ nm (95th percentile 26.2 nm, 0/50 $\geq 76.2$ nm); (ii) on 43L ROI 1 ($d_\perp \geq 125$ nm) with a riser-pinned shift ($A = 1.25$ GHz at $d = 0$, leaving $7.7 \times 10^{-5}$ GHz at 127 nm), flat noise (mean $\Delta f(d_0) = 0.033$ GHz vs. observed 0.94 GHz; 0/50 joint exceedances with $\delta \geq 76.2$ nm and $\Delta f(d_0) \geq 0.47$ GHz); (iii) on full 43L ($d_\perp \geq 0$) with a riser-pinned shift, $19.50 \pm 2.90$ nm (95th percentile 24.3 nm, 0/50 $\geq 76.2$ nm); and (iv) on 59L ROI 2 ($d_\perp \geq 0$) with a riser-pinned shift ($A = 1.54$ GHz, $\delta_{2,\text{pin}} = 17.99$ nm), $25.96 \pm 3.65$ nm (95th percentile 32.9 nm, 0/50 $\geq 89.9$ nm)—giving an exact one-sided 95% Clopper–Pearson binomial upper bound of $1 - 0.05^{1/50} = 5.8\%$ in every case. Synthetic ring-down benchmarks over $t \in [14, 215]$ ps (Fig. S4, A and B) similarly confirm that broadband ($>18$ GHz) and unfiltered linear-baseline damped-cosine fits accurately recover ground-truth $Q$ across $Q \in [20, 200]$, whereas $\pm 3.2$-GHz narrowband Hilbert envelopes flatten near $Q \approx 11$ to 15. Because per-strip decay-rate uncertainties over the finite 201-ps fit window are $\sigma_\Gamma \approx 0.45$ to $0.60$ $\text{ns}^{-1}$, weakly damped interior strips with $\Gamma \lesssim 0.55$ $\text{ns}^{-1}$ ($<11\%$ decay across 201 ps, corresponding to $Q > 250$) approach the finite-window resolution limit and positivity floor ($\Gamma_{\text{min}} = 0.20$ $\text{ns}^{-1}$); propagating asymmetric $\pm 1$ s.e. intervals $[\pi f/(\Gamma + \sigma_\Gamma), \pi f/\max(\Gamma - \sigma_\Gamma, \Gamma_{\text{min}})]$ (Fig. 2B) and averaging $\Gamma$ via inverse-variance weighting across 90- to 145-nm step-distance bins with an explicit $Q > 250$ resolution ceiling (Fig. 2D; restricting 19° 43L to $d_\perp \leq 545$ nm before the outer free vacuum edge) suppresses hyperbolic $1/\Gamma$ noise amplification while preserving exact near-step precision.

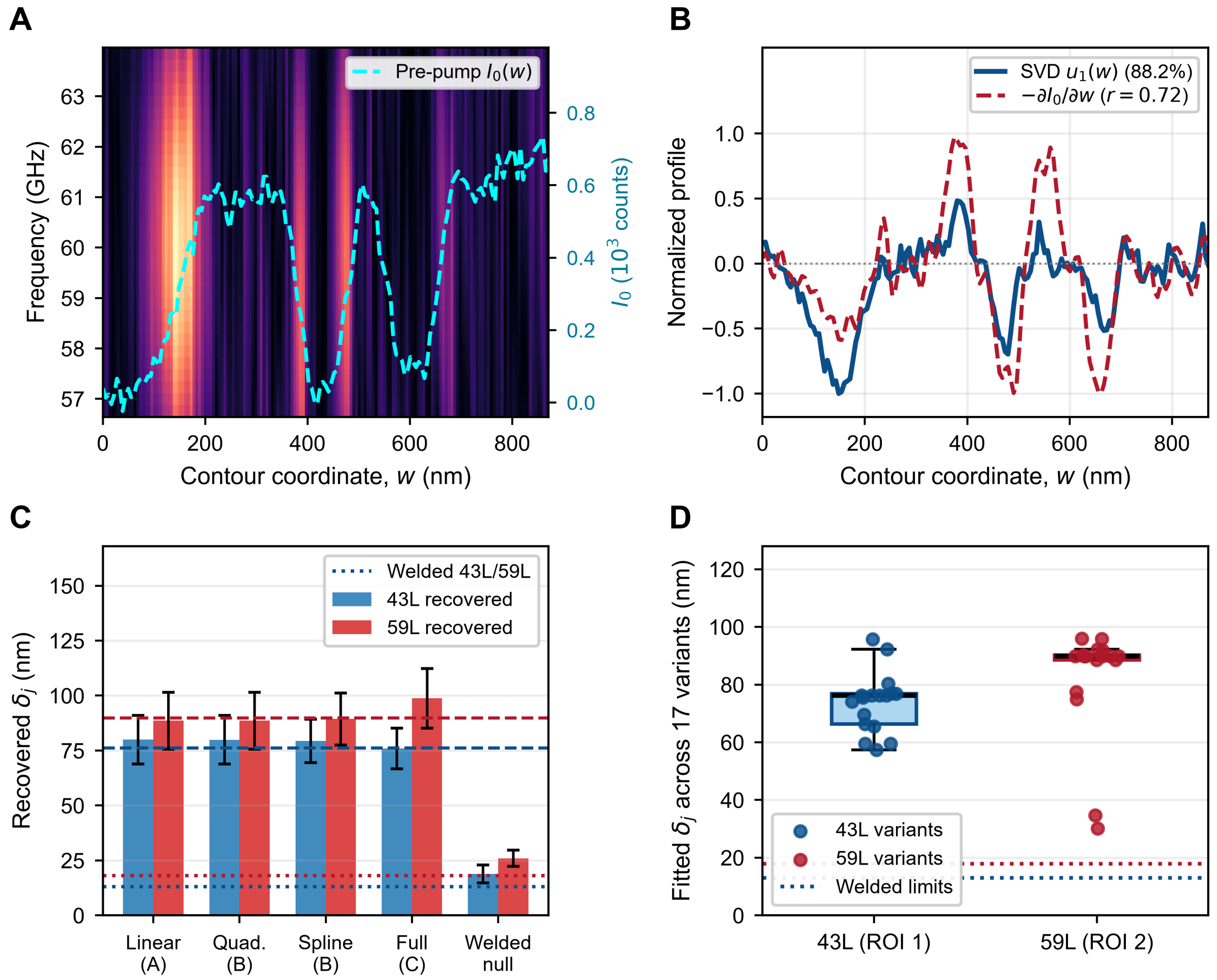

**Fig. S3. Phase-rectified SVD diffraction demodulation, exact-pipeline welded-null controls, and 17-variant sensitivity spread.** (**A**) Normalized transverse Bragg-flank spectrogram across ROI 1 at $d_\perp = 281$ nm overlaid with pre-pump bend-contour intensity $I_0(w)$ (cyan dashed curve, right axis in $10^3$ counts). (**B**) Leading narrowband spatial singular vector $u_1(w)$ ($s_1^2 = 88.2\%$, solid navy) compared with smoothed $-\partial I_0/\partial w$ (dashed crimson, $r = 0.715$). (**C**) Fifty-trial paired Monte Carlo synthetic rocking-curve benchmark across Regimes A, $B_{quad}$, $B_{spline}$, and C (soft truths 76.2 and 89.9 nm, dashed lines) alongside 50-trial exact-pipeline Welded-Null Regime C controls (welded truths 13.1 and 18.0 nm, dotted lines; recovered $18.8 \pm 4.1$ and $26.0 \pm 3.6$ nm, $0/50 \geq$ observed, one-sided 95% binomial upper bound 5.8%; error bars: $\pm 1$ MC SD). (**D**) Sensitivity spread of $\delta_1$ and $\delta_2$ across 17 extraction variants showing medians, IQRs, and full min–max ranges.

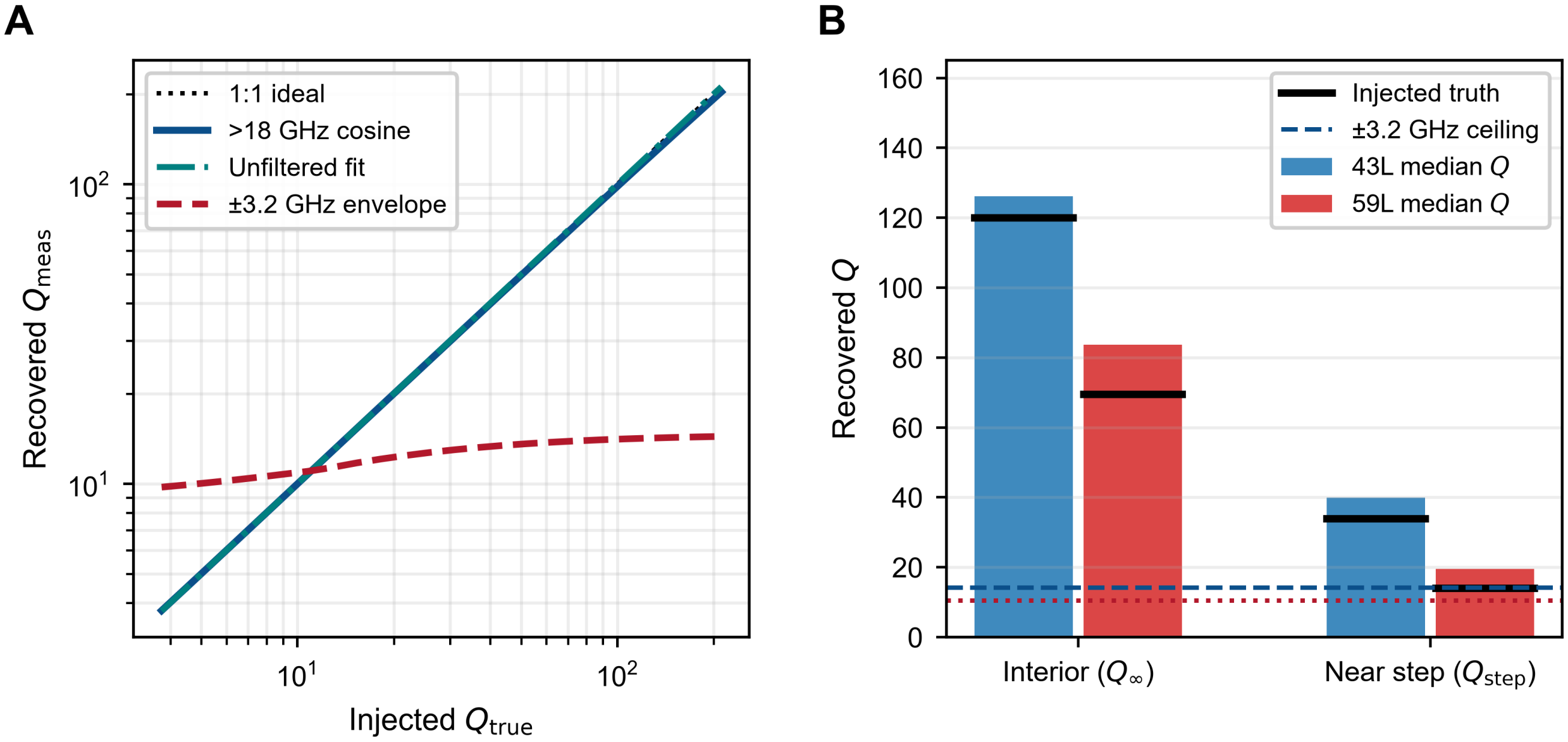

**Fig. S4. Synthetic $Q$-estimator response over $t \in [14, 215]$ ps and Regime C quality-factor recovery.** (**A**) Simulated estimator response on 60-GHz ring-down traces ($t \in [-18, +222]$ ps with linear drift, fitted over [14, 215] ps) comparing broadband (>18 GHz) damped-cosine fits (navy), genuinely unfiltered linear-baseline damped-cosine fits (teal dash-dot), and ±3.2-GHz narrowband Hilbert envelope fits (crimson dashed) against the 1:1 line. (**B**) Median recovered $Q$ across 50/50 converged Regime C trials on 43L and 59L compared with injected ground-truth $Q$ markers (horizontal black bars: 120.0/34.0 and 69.5/14.0) and ±3.2-GHz envelope ceilings (14.1 and 10.5).

**Table S2. Descriptive 17-variant signal-processing sensitivity audit on primary scan 5-31 Run 7 (correlated analysis choices).**

| Variant Family | Tested Variations | 43L $\delta_1$ Range (nm) | 59L $\delta_2$ Range (nm) |
| --- | --- | --- | --- |
| Baseline (V0) | BW = ±4.0 GHz, $\sigma_s$ = 0.6, aligned, SNR-weighted | 76.2 | 89.9 |
| Narrowband weight window (V1–V3) | BW = ±3.2, ±3.6, ±4.8 GHz | 76.2 – 76.9 | 89.9 – 89.9 |
| Spatial smoothing (V4–V6) | $\sigma_s$ = 0.0 (unsmoothed), 0.3, 1.0 strips | 59.5 – 74.1 | 74.9 – 95.9 |
| Alignment & weighting (V7–V8) | Unaligned strips; unweighted OLS | 80.2 – 92.3 | 30.1 – 77.4 |
| Direct time-domain estimator (V9) | Direct SVD damped-cosine frequency $f_{\mathrm{TD}}(d_\perp)$ | 95.7 | 34.6 |
| Outer fit cutoff (V10–V13) | $d_{\mathrm{max}}$ = 650, 720, 780, 850 nm | 66.4 – 76.2 | 88.5 – 92.2 |
| Near-step strip exclusion & arc (V14–V16) | Drop first 1–2 fitted strips; unprojected arc $s$ | 57.3 – 76.9 | 89.9 – 90.2 |
| **17-Variant Summary** | **Median [IQR] (Full Min–Max)** | **76.2 [66.4, 76.9] (57.3–95.7)** | **89.9 [88.5, 90.2] (30.1–95.9)** |

**Table S3. Paired 50-trial Monte Carlo synthetic benchmark (50/50 converged) and exact-pipeline welded-truth controls.**

| Synthetic Regime (50/50 Converged) | 43L Mean ± SD (nm) | 59L Mean ± SD (nm) | Mean Bias vs. Truth / False-Positive Check |
| --- | --- | --- | --- |
| Regime A (Linear $-\partial I_0/\partial w$; truth 76.24 / 89.86) | 79.93 ± 11.02 | 88.55 ± 12.96 | +3.69 / −1.31 nm (baseline offset) |
| Regime $B_{quad}$ ($+ ½I_0''\Delta w^2$, shared noise) | 79.91 ± 11.00 | 88.61 ± 12.93 | +3.66 / −1.25 nm ($B_{quad} - A$: −0.03 / +0.06) |
| Regime $B_{spline}$ (Exact spline $I_0(w - \Delta w)$) | 79.40 ± 9.88 | 89.33 ± 11.82 | +3.16 / −0.53 nm ($B_{spline} - A$: −0.53 / +0.78) |
| Regime C (+ 1-px drift + $s_2^2$ rank-2 mixing) | 75.90 ± 9.27 | 98.79 ± 13.54 | −0.34 / +8.93 nm (C − A: −4.03 / +10.23) |
| Welded-Truth Exact Pipeline (Primary ROI domains) | 18.84 ± 4.15 (95th pct.: 26.2) | 25.96 ± 3.65 (95th pct.: 32.9) | 0/50 ≥ obs. (one-sided 95% binomial UB: 5.8%) |
| Welded-Truth 43L Full $d_\perp \geq 0$ & Post-125 Riser | 19.50 ± 2.90 (95th pct.: 24.3) | — | Post-125 riser joint ($\delta$ & $\Delta f$): 0/50 (95% UB: 5.8%) |

## Section S4. Matched Sequential versus Randomized Profiles and Exclusion of Lower-Left Twisted/Moiré Sector

Overlaying riser-referenced spatial profiles from randomized delay-order scan 2019-05-31 Run 4 directly onto sequential Run 7 (aligned strictly on pre-pump $t < -2$ ps frames; Fig. S5A and Table S1) shows consistent terrace frequency separation (asymptote differences +0.29 GHz on 43L and 0.00 GHz on 59L), while Run 6 likewise exhibits a −36% near-step $Q$ drop, ruling out monotonic delay-order drift. Wide-band (30 to 63 GHz) dominant-frequency mapping masked uniformly over 30 to 63 GHz (SNR > 3.8; Fig. S5B) displays the step-clipped ROI 1 and ROI 2 corridor polygons relative to the structurally distinct lower-left ~34.7-GHz twisted/moiré sector (visible in the lower-left field of view and excluded from analysis in Ref. (*20*)), confirming zero spatial overlap.

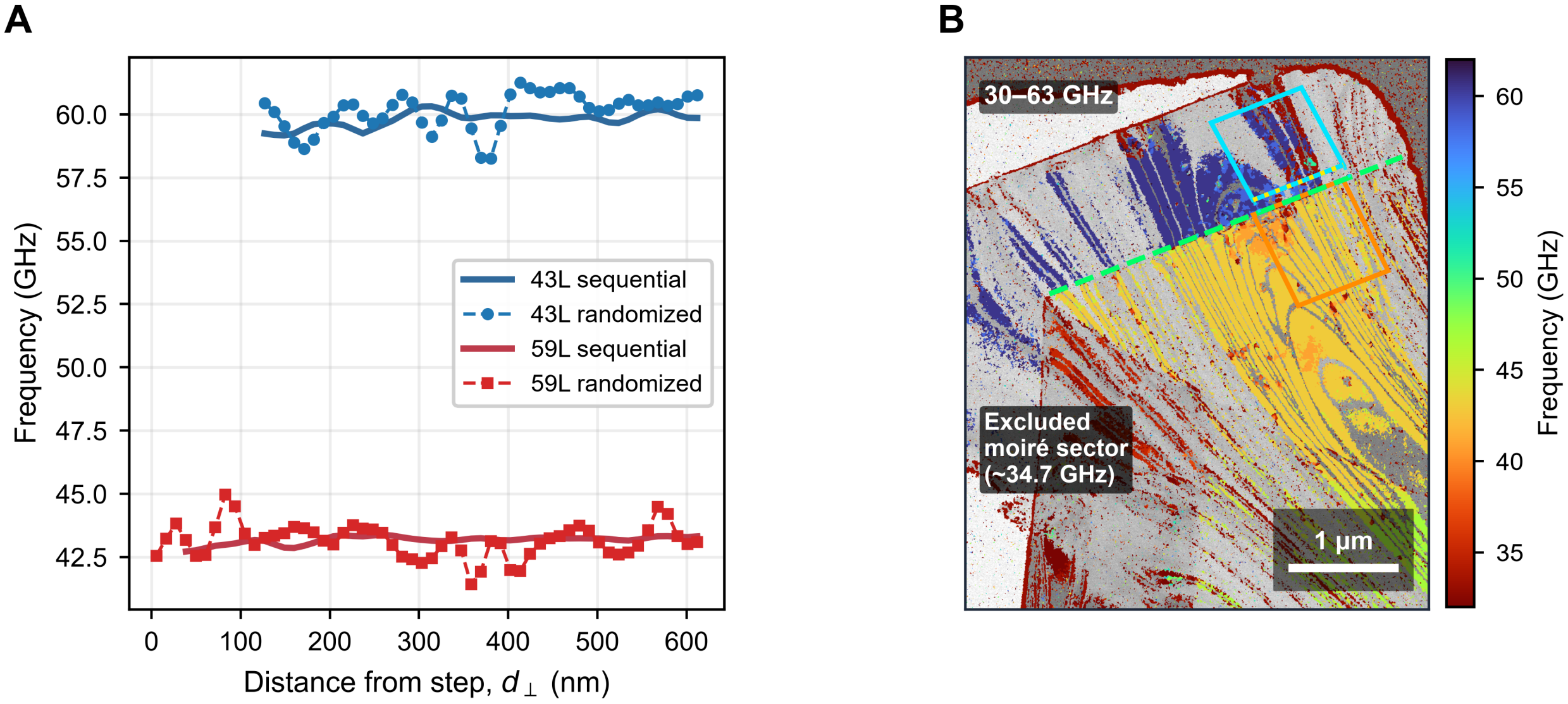

**Fig. S5. Matched sequential versus randomized spatial profiles and wide-band (30–63 GHz) ROI survey.** (**A**) Direct spatial overlay of sequential 5-31 Run 7 (solid lines) and randomized delay-order 5-31 Run 4 (dashed markers) frequency profiles on riser-referenced coordinates ($d_\perp \geq 125$ nm on 43L, $d_\perp \geq 0$ on 59L). (**B**) Full-band (30 to 63 GHz, uniform SNR > 3.8 mask; gray shows pre-pump BF where SNR ≤ 3.8) frequency map with Step A riser (green dashed) and ROI 1/ROI 2 corridors (cyan/orange) separated from the excluded lower-left ~34.7-GHz twisted/moiré sector. Scale bar, 1 μm (**B**).

## Section S5. 28-Node Chebyshev Rayleigh–Lamb Solver, Constitutive Gap Sweep, and 2D Stepped-Plate FDTD

Guided plate modes and 2D wavefields in the sagittal ($x = d_\perp, z$) plane obey the coupled orthotropic elastodynamic equations (*52, 53, 55*)

$$\rho\, \partial^2 u_x/\partial t^2 = C_{11}\, \partial^2 u_x/\partial x^2 + C_{44}\, \partial^2 u_x/\partial z^2 + (C_{13} + C_{44})\, \partial^2 u_z/\partial x \partial z \qquad \text{(S3)}$$

$$\rho\, \partial^2 u_z/\partial t^2 = C_{44}\, \partial^2 u_z/\partial x^2 + C_{33}\, \partial^2 u_z/\partial z^2 + (C_{13} + C_{44})\, \partial^2 u_x/\partial x \partial z \qquad \text{(S4)}$$

under traction-free surfaces $\sigma_{zz}(\pm h/2) = \sigma_{xz}(\pm h/2) = 0$. Discretizing ($u_x(z)$, $u_z(z)$) across $N = 28$ Chebyshev–Gauss–Lobatto nodes in $z \in [-h/2, +h/2]$ with Clenshaw–Curtis weak-form natural traction-free boundaries and $z$-mirror parity projection (analyze_0001_lamb_mode_conversion.py) converges across all 95 wavevectors $k_\perp \in [0, 0.092]$ rad/nm to max $|\Delta f_{S0}| = 1.18 \times 10^{-6}$ GHz and max $|\Delta f_{S1}| = 1.23 \times 10^{-7}$ GHz relative to $N = 40$ nodes, with normalized surface traction residuals max $|\sigma_{zz}(\pm h/2)|/\sigma_{rms} \leq 1.9 \times 10^{-4}$ and max $|\sigma_{xz}(\pm h/2)|/\sigma_{rms} \leq 6.1 \times 10^{-4}$ at $k^*_{\perp,2} = 0.0405$ rad/nm ($\lambda^* = 155$ nm). Experimentally, tracking the primary continuous [0001] Bragg contour crossing Step A ($x_0 \approx 746$ px, 8.51-nm $d_\perp$ grid, 270-nm step-parallel width) and demodulating each transverse row by $w_{anti}(d_\perp, w) \propto \text{sgn}(g_w)|g_w|^{0.7}\sigma_{dyn}^{0.5}$ (with $g_w = -\partial I_0/\partial w$, post-pump 25- to 52-GHz variance $\sigma_{dyn}^2$, and $\sum_w |w_{anti}| = 1$) yields an unsmoothed (>18 GHz, 1024 × 1024 2D-FFT) outgoing ($+d_\perp$) spectral peak on 59L at 42.0 to 43.0 GHz ($k_\perp = 0.0346$ rad/nm, $\lambda = 181.5$ nm, phase velocity $v_p = 7.62$ to 7.80 km/s inside the $v_{S0}$ = 6.71 km/s causal packet front, forward-to-backward spectral power ratio 5.82× to 7.28×, crest-ridge fit 7.38 ± 0.42 km/s reflecting dispersive avoided-crossing level repulsion; finite 200-ps × 2.2-μm window FWHM $\Delta f$ = 7.2 GHz, $\Delta k$ = 0.0041 rad/nm), while an independent secondary [0001] contour on the left side of 59L ($x_0$ = 468 px) reproduces strong outgoing step-launched wavepackets (3.90× forward-to-backward power ratio, peak spectral SNR > $10^3$). Using the theoretical bulk cutoff $f_B = v_c/(2h)$, the uncoupled $S_1$ cutoff intersects $v_{S0}k_\perp/(2\pi)$ at the thickness- and density-independent dimensionless wavevector $k_B^* h = \pi v_c/v_{S0} = \pi[C_{33}/(C_{11} - C_{13}^2/C_{33})]^{1/2} = 1.501$ (Fig. S6A), whereas evaluating $k_{\perp,2}^* = 2\pi f_{2,\infty}/v_{S0} = 0.04050$ rad/nm at measured $f_{2,\infty}$ = 43.25 GHz gives $k_{\perp,2}^* h_2 = 1.470$ at $h_2$ = 36.3 nm ($k_{\perp,1}^*$ = 0.0562 rad/nm on 43L). Controlled constitutive sweeps at $k_{\perp,2}^*$ isolate the coupling physics: bulk constants ($C_{13}$ = 23, $C_{44}$ = 19 GPa) open a 7.90-GHz gap (39.46 and 47.36 GHz at nominal $h_2$, or 38.78 and 46.52 GHz at $h_2^{\mathrm{eq}}$ = 37.06 nm; uniform-density basal fractions $\int |u_x|^2 \mathrm{d}z / \int (|u_x|^2 + |u_z|^2)\mathrm{d}z$ = 48.0% on $S_0$ and 58.7% on $S_1$; Fig. S6B); setting $C_{13} = 0$ at $C_{44}$ = 19 GPa collapses the gap by 99.6% to 0.030 GHz, whereas lowering $C_{44}$ to 1.8 GPa at $C_{13}$ = 23 GPa preserves a 5.86-GHz gap. Comparing our 2D coupled 43L/59L stepped-plate Virieux FDTD simulation (1500 nm × 192 ps Hann FFT aperture; Fig. 5, C and D, and Fig. S6C) against a matched unstepped 59L/59L flat-plate control under identical whole-flake *c*-axis prestress ($\sigma_{xx}^0 = 0$) confirms 0.02% lateral flux across $x = \pm 150$ nm and flat damped-cosine $Q_{DC}$ (6944 → 6944; wavelength-smoothed two-window RMS proxy ~471) in the unstepped plate versus 11.6 to 21.0% net lateral sagittal flux out of $|x| \leq 150$ nm, strong $+d_\perp$ basal strain power along the $S_0$ branch (Fig. S6C), and near-step $Q_{DC}$ collapse from >4000 (at 600 nm) to 25.5–66.7 (at 30 nm; smoothed RMS proxy ~474–479 → 49–56, −88 to −90%) across the 16-layer step.

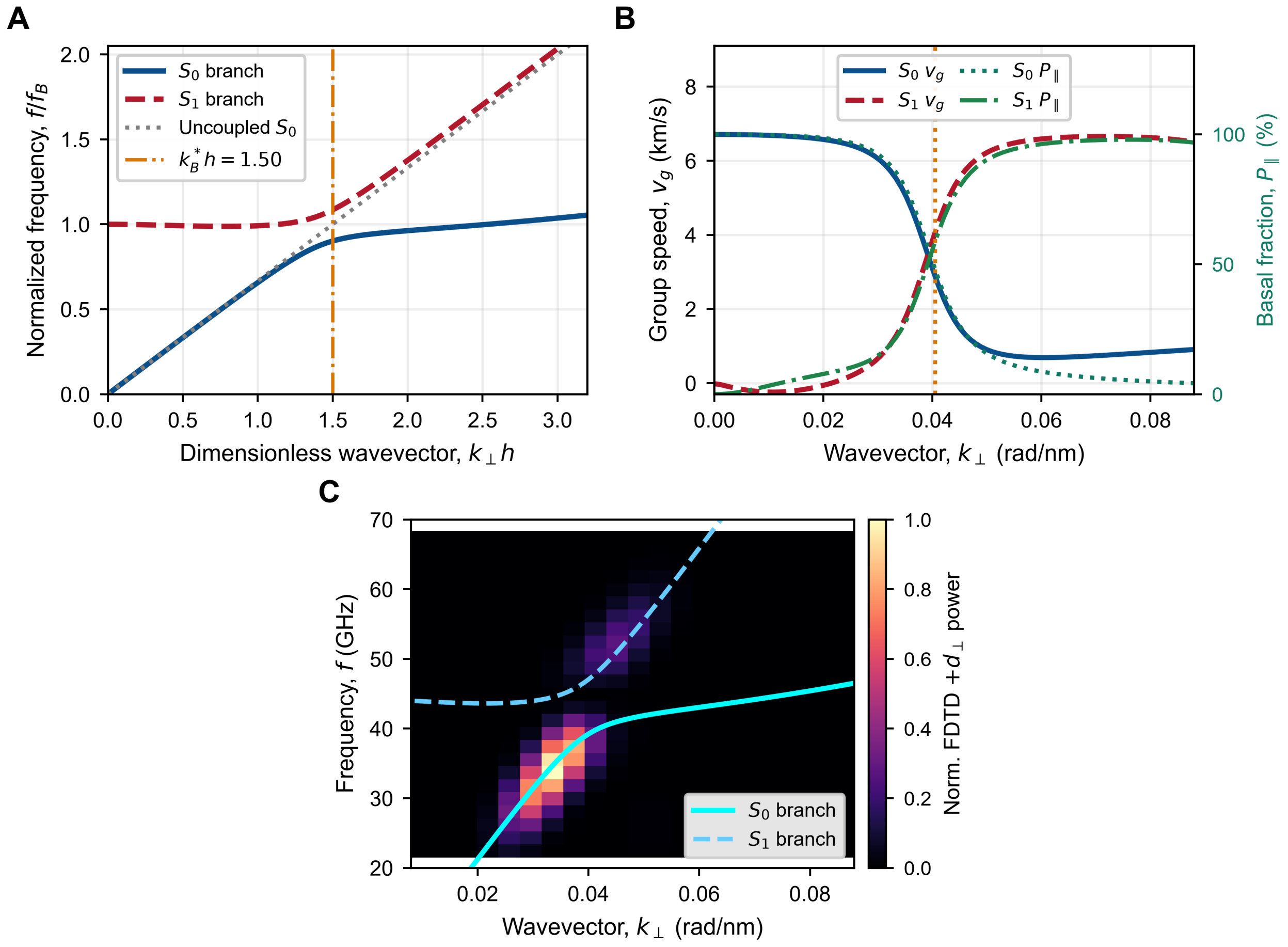

**Fig. S6. Numerical 28-node orthotropic plate dispersion, mode polarization exchange, and 2D stepped-plate FDTD spectrum.** (**A**) Dimensionless symmetric Chebyshev dispersion $f/f_B$ versus $k_\perp h$ for 2H-$MoS_2$ ($f_B$-normalized crossing $k_B^* h = \pi v_c/v_{S0} = 1.501$). (**B**) Group velocities $v_g = \partial\omega/\partial k_\perp$ and basal displacement fractions $P_\parallel$ of $S_0$ (48.0% at $k_{\perp,2}^*$) and $S_1$ (58.7% at $k_{\perp,2}^*$) on 59L ($h_2 = 36.3$ nm; amber dotted line marks $k_{\perp,2}^* = 0.0405$ rad/nm). (**C**) Normalized forward ($+d_\perp$) 2D Fourier spectrum (1500 nm × 192 ps Hann aperture) of depth-averaged basal strain $\partial u_x/\partial x$ on 59L from the 2D stepped-plate FDTD simulation under whole-flake $\sigma_{xx}^0 = 0$ prestress (matched unstepped 59L/59L flat-plate control max $|\varepsilon_{xx}| = 9.1 \times 10^{-4}$ vs. stepped $1.2 \times 10^{-2}$, net lateral flux 0.02% vs. 11.6%).

## Section S6. Exploratory Short-Time Sliding-Window Trajectories, $Hann^2$ Overlap SEIF, and Stationary Nulls

To test whether the softened step-edge boundary layer evolves during the 222-ps post-pump record, short-time frequency profiles were evaluated across overlapping Hann windows ($W$ = 54, 66, 78, and 90 ps; step $\Delta t_c = 12$ ps) on 59L (analyze_sliding_relaxation_and_svd_validation.py; Fig. S7, A to C, and Table S4). Windowed profiles at $W = 66$ ps show a narrower single-window fit at $t_c = 177$ ps ($\delta_2 = 17.6$ nm) than at $t_c = 45$ ps ($\delta_2 = 116.3$ nm), while the full trajectory exhibits nonmonotonic excursions (SEs of 105 to 238 nm at 51 to 63 ps and an 8.0-nm lower-bound hit near 93 to 105 ps; Fig. S7, A and B), with first-two → last-two window pair means decreasing across all four window widths ($79.6 \rightarrow 25.9$ nm at $W = 54$ ps; $98.1 \rightarrow 35.5$ nm at $W = 66$ ps, slope $-0.59 \pm 0.51$ nm/ps; $123.2 \rightarrow 44.7$ nm at $W = 78$ ps; $130.4 \rightarrow 58.0$ nm at $W = 90$ ps). Overlapping Hann windows share discrete frames with normalized squared-Hann taper overlap $R_{\mathrm{ij}} = \sum_{\mathrm{t}} w^2_{\mathrm{Hann}}(t - t_{\mathrm{i}}) w^2_{\mathrm{Hann}}(t - t_{\mathrm{j}}) / \sum w^4_{\mathrm{Hann}}$ (Fig. S7D) (*56–58*), yielding OLS slope standard-error inflation factors $\mathrm{SEIF} = (\mathbf{x}^{\mathrm{T}} \mathbf{R}_{\mathrm{valid}} \mathbf{x} / \mathbf{x}^{\mathrm{T}} \mathbf{x})^{1/2} = 1.56\times$ to $2.21\times$ (Table S4). Across 50 3D synthetic 59L realizations (50/50 converged) holding $\delta_{2,\mathrm{true}} = 89.9$ nm strictly stationary while injecting empirical differential $Q(d_\perp)$ ($69.5 \rightarrow 14.0$) and pre-pump noise, the simulated null slope is $-0.14 \pm 0.60$ nm/ps at $W = 66$ ps ($-0.18 \pm 1.09$ nm/ps at $W = 90$ ps), with 10/50 stationary-null draws $\leq -0.59$ nm/ps (Phipson–Smyth $(b + 1)/(N + 1) = 0.22$ at $W = 66$ ps; $p = 0.35$ at $W = 90$ ps; Fig. S7B). Similarly, inter-terrace softening residual correlations ($r = -0.10$ to $-0.20$, two-sided Phipson–Smyth $p = 0.73$ to $0.86$ vs. 5000 white-noise cavity pairs filtered by $\mathbf{R}_{\mathrm{Hann}}$; Fig. S7E and Table S4) are compatible with the uncoupled null. Spatially averaging the step-boundary cavity loss law $Q^{-1}_{\mathrm{j,step}}(d_\perp) = [\Delta\Gamma_{\mathrm{j}} / (\pi f_{\mathrm{j}}(d_\perp))] \exp(-d_\perp / \delta_{\Gamma,\mathrm{j}})$ (Eq. 3) across a finite terrace width $L_{\mathrm{terrace}}$ yields the mean step-density penalty $\langle Q^{-1}_{\mathrm{j,step}} \rangle \propto (\delta_{\Gamma,\mathrm{j}} / L_{\mathrm{terrace}})[1 - \exp(-L_{\mathrm{terrace}} / \delta_{\Gamma,\mathrm{j}})]$.

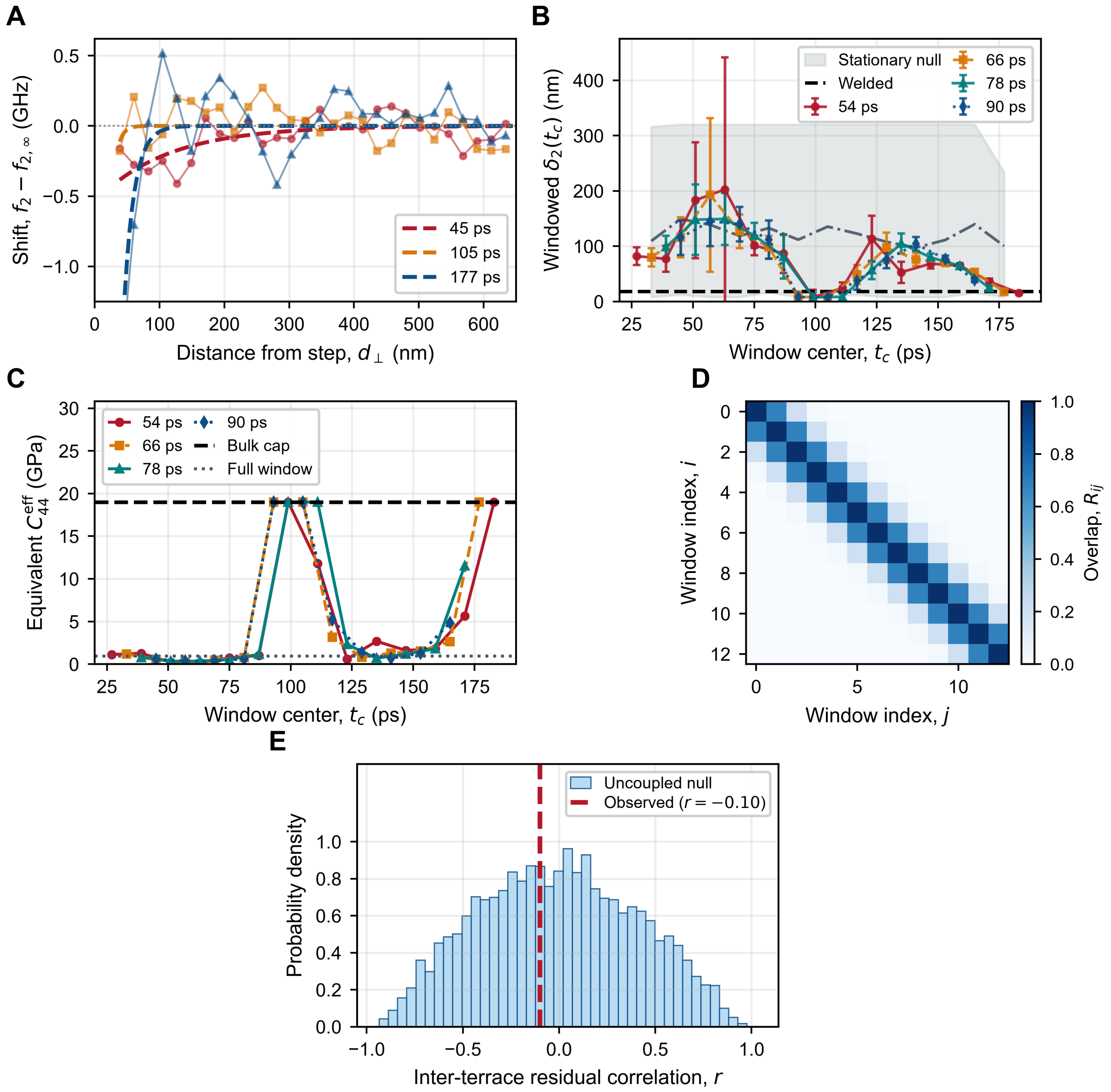

**Fig. S7. Short-time sliding-window trajectories, 3D stationary differential-damping null, and squared-Hann overlap controls.** (**A**) Windowed frequency-shift profiles $f_2(d_\perp, t_c) - f_{2,\infty}$ on 59L ($W = 66$ ps) at early ($t_c = 45$ ps, $\delta_2 = 116.3$ nm), mid ($t_c = 105$ ps, 8.0-nm lower bound), and late ($t_c = 177$ ps, $\delta_2 = 17.6$ nm) delays. (**B**) Pointwise $\delta_2(t_c)$ trajectories (±1 Jacobian s.e.) across $W = 54$, 66, 78, and 90 ps compared against the 50-trial $W = 66$ ps 3D stationary-$\delta_2$ + differential-$Q$ null (16th–84th percentile gray band, dash-dotted mean, one-sided $p = 0.22$) and welded bulk limit (18.0 nm, black dashed). (**C**) Conditional static-strip modulus trajectories $C_{44,2}^{\mathrm{eff}}(t_c)$ (capped at bulk 19.0 GPa where $\delta_2 \leq 18.0$ nm). (**D**) Discrete squared-Hann taper-overlap matrix $\mathbf{R}_{\mathrm{Hann}}$ ($W = 66$ ps, $\Delta t_c = 12$ ps, SEIF = 1.77×). (**E**) Inter-terrace softening residual correlation ($r = -0.10$, two-sided $p = 0.83$) versus 5000-trial uncoupled $\mathrm{Hann}^2$ null.

**Table S4. Correlated multi-window summaries, first-two / last-two window pair means, model $\mathrm{Hann}^2$ SEIF, and null tests on 5-31 Run 7.**

| Window $W$ (ps) | Windows $M$ (Model | 59L First-2 → Last-2 | Linear Slope ± $\mathrm{SE}_{\mathrm{eff}}$ | Residual $r$ (2-Sided |
| --- | --- | --- | --- | --- |

| | SEIF) | Mean $\delta_2$ (nm) | (nm/ps) | Uncoupled Null $p$) |
|---|---|---|---|---|
| 54 ps | 14 (1.56×) | 79.6 (27,39 ps) → 25.9 (171,183 ps; end: 15.7) | −0.63 ± 0.43 | −0.138 ($p = 0.73$) |
| 66 ps | 13 (1.77×) | 98.1 (33,45 ps) → 35.5 (165,177 ps; end: 17.6) | −0.59 ± 0.51 (null: −0.14 ± 0.60, $p = 0.22$) | −0.100 ($p = 0.83$) |
| 78 ps | 12 (1.98×) | 123.2 (39,51 ps) → 44.7 (159,171 ps; end: 24.6) | −0.64 ± 0.58 | −0.102 ($p = 0.86$) |
| 90 ps | 11 (2.21×) | 130.4 (45,57 ps) → 58.0 (153,165 ps; end: 39.1) | −0.61 ± 0.80 (null: −0.18 ± 1.09, $p = 0.35$) | −0.205 ($p = 0.77$) |

# Legends for Movies S1 and S2 and Data S1

**Movie S1. Real-space 29°-tilted 4D-UEM cavity oscillations and step-localized ring-down across Step A.** (**A**) Single-pass .ulg acquisition-order registered bright-field image (2019-05-31 Run 7, 29° tilt, 5.51 nm/pixel, 241 frames on $t \in [-18, +222]$ ps, $\Delta t = 1.0$ ps, 20 frames/s playback) overlaid with normalized acoustic contrast $\Delta I(x, y, t)/I_0$ (for single-frame visualization, each frame is spatially smoothed with Gaussian $\sigma = 1.6$ pixels = 8.8 nm and temporally band-passed over 35 to 66 GHz with a 3rd-order zero-phase Butterworth filter; vacuum and the excluded lower-left twisted/moiré sector are masked). The 43L ($h_1 = 26.4$ nm, ~60.0 GHz) and 59L ($h_2 = 36.3$ nm, ~43.3 GHz) terraces oscillate across Step A ($d_\perp = 0$, $\Delta h = 9.8$ nm, green dashed line) within step-clipped corridors (cyan and orange). (**B** and **C**) Synchronized broadband (>18 GHz high-passed) rank-1 SVD space–time map on 59L (**B**) and real-time waveform build-up (**C**) comparing persistent interior oscillation ($d_\perp = 579$ nm, single-strip $Q = 127 \pm 56$) with rapid near-step ring-down ($d_\perp = 39$ nm, single-strip $Q = 16.8 \pm 2.2$; matching Fig. 2A).

**Movie S2. Real-space [0001] zone-axis 4D-UEM imaging of directional basal $S_0$ Lamb-wave launching from Step A.** (**A**) Single-pass registered [0001] zone-axis bright-field image (2019-05-21 Run 7, 0° tilt, $\{hk0\}$ $\mathbf{g} \cdot \mathbf{u}_z \approx 0$, 8.51 nm/pixel, 201 uniform delay frames on $t \in [-8, +192]$ ps, $\Delta t = 1.0$ ps, 20 frames/s playback) overlaid with band-passed basal-sensitive contrast $\Delta I(x, y, t)/I_0$ (spatial Gaussian $\sigma = 1.8$ pixels = 15.3 nm; 3rd-order zero-phase Butterworth bandpass 25 to 52 GHz matching Fig. 3, A and B), marking Step A (green dashed) and the tracked 43L (cyan) and 59L (orange) [0001] bend-contour corridors as ~42- to 44-GHz wavefronts emerge from $d_\perp = 0$. (**B** and **C**) Synchronized band-passed contour-tracked [0001] space–time contour plots on 43L (**B**) and 59L (**C**) with live delay cursors, causal $S_0$ packet-front guides ($v_{S0} = 6.71$ km/s), and dispersive avoided-crossing phase-crest velocity ($v_p = 7.80$ km/s at 43.0 GHz on 59L).

**Data S1. Standalone Python analysis, 2D elastodynamic FDTD, synthetic forward-modeling, figure-generation, and movie-generation scripts.** Archive containing all 13 standalone Python (.py) modules and README_Scripts.txt reproducing the raw .dm3 calibration, single-pass .ulg drift mitigation, orthotropic Saint-Venant and variable-$C_{44}$ BVP inversions, broadband and unfiltered SVD $Q(d_\perp)$ fitting, 50-trial nonlinear rocking-curve and exact-pipeline welded-null Monte Carlo benchmarks, 28-node Chebyshev Rayleigh–Lamb dispersion, matched flat-versus-stepped 2D Virieux FDTD simulations, sliding-window null controls, 600-DPI figures, and Movies S1 and S2.

# Supplementary References